\documentclass[aps,prb,reprint,superscriptaddress,nofootinbib,longbibliography]{revtex4-2}
\usepackage{amsmath,amssymb,bm}
\usepackage{graphicx}
\usepackage{xcolor}
\usepackage[colorlinks=true,linkcolor=blue,citecolor=blue,urlcolor=blue]{hyperref}
\usepackage{orcidlink}

\newcommand{\hw}{\hbar\omega_0}
\newcommand{\meV}{\,\mathrm{meV}}
\newcommand{\icm}{\,\mathrm{cm^{-1}}}
\newcommand{\av}[1]{\langle\!\langle #1\rangle\!\rangle}
\newcommand{\Lor}{\mathcal{L}}
\begin{document}
\title{Spontaneous selection of optical-phonon handedness in population-inverted graphene}
\author{Ahmad R. T. \surname{Nugraha}\orcidlink{0000-0002-5108-1467}}\email{ahma080@brin.go.id}
\affiliation{Research Center for Quantum Physics, National Research and Innovation Agency (BRIN), South Tangerang 15314, Indonesia}
\affiliation{Department of Engineering Physics, School of Electrical Engineering, Telkom University, Bandung 40257, Indonesia}
\author{S \surname{Solihin}\orcidlink{0009-0005-0404-8751}}\email{solihin@ui.ac.id}
\affiliation{Research Center for Quantum Physics, National Research and Innovation Agency (BRIN), South Tangerang 15314, Indonesia}
\affiliation{Department of Physics, Faculty of Mathematics and Natural Sciences, Universitas Indonesia, Depok 16424, Indonesia}
\date{\today}
\begin{abstract}
Can the atoms in graphene spontaneously choose to rotate clockwise or counterclockwise when the light that supplies the energy favors neither direction? We study this question for an optical phonon, a vibration in which graphene's two carbon sublattices move relative to each other. When light creates a population inversion, excited electrons can emit phonons and amplify both senses of rotation at the same initial rate. As the vibration grows, the two rotations compete for the same electrons. In our model, a small excess of one rotation reduces the gain available to the opposite rotation twice as strongly as it reduces its own gain. This competition makes linear motion unstable and allows a random fluctuation to select either of two stable circular motions. The selected rotation determines the sign of the electronic Dirac mass. At the reference carrier temperature of 1000 K and quasi-Fermi level of 250 meV, the steady vibration opens a 23 meV gap at the Dirac points. Reaching 95\% of the steady intensity takes about 36 to 41 ps in our simulations and requires sustained inversion. A weak pulse that favors one rotation during this growth could offer a way to write the sign of a transient Dirac mass in graphene, with the excited carriers supplying the amplification.
\end{abstract}
\maketitle

\section{Introduction}

A circular vibration of the carbon atoms in graphene can open a gap at the Dirac points. The two degenerate components of the zone-center $E_{2g}$ optical phonon correspond to in-plane displacements of one sublattice against the other. When components of equal amplitude oscillate a quarter period out of phase, the relative displacement rotates and modulates the three nearest-neighbor hoppings in succession. Circularly polarized vibrations carry phonon angular momentum on hexagonal lattices~\cite{ZhangNiu2015,Zhu2018}, and calculations of phonon-dressed graphene have shown how this periodic motion modifies the Dirac bands~\cite{Hubener2018}. Just as circularly polarized light opens a topological gap in graphene~\cite{Oka2009}, reversing the sense of lattice rotation reverses the sign of the induced Haldane mass~\cite{Haldane1988,Yao2026}. If the pump supplies energy without favoring either sense of rotation, what determines the sign of the mass?

Graphene offers a way for the electrons themselves to amplify the lattice vibration. In nearly neutral graphene, a zone-center optical phonon can decay by promoting a valence electron into the conduction band. This process accounts for much of the Raman $G$ linewidth, with a smaller contribution from anharmonic phonon decay~\cite{Lazzeri2006,LazzeriMauri2006,Bonini2007}. Optical pumping can transiently invert the occupations of the two Dirac bands~\cite{Li2012,Gierz2013,Winzer2013}. An inverted transition favors phonon emission as a conduction electron fills a valence hole. Girotto and Novko found optical-phonon gain in first-principles calculations of photoexcited graphene~\cite{Girotto2023}. For an isotropic inversion with equal valley populations, however, the two circular components have the same linear gain. The sign of the phonon linewidth therefore leaves the polarization of the growing mode undetermined.

Spontaneous phonon handedness under a drive with no preferred helicity has a precedent. Ren \emph{et al.} showed that spin-phonon feedback in a paramagnet can destabilize a mirror-symmetric response to linearly polarized light and produce two lattice motions with opposite handedness~\cite{Ren2024}. In graphene, the two components of the $E_{2g}$ mode draw gain from the same interband transitions. A circular vibration couples equally strongly to transitions in every momentum direction around a Dirac cone. A linear vibration of the same total intensity couples strongly along some directions and leaves transitions along the perpendicular directions undriven. As stimulated emission depletes the inversion, this angular dependence lets the two polarizations compete even though their small-signal gains are equal.

In this work, we derive that competition from the Dirac electron-phonon matrix elements and determine the stability of the resulting lattice motion. For an isotropic carrier reservoir in our relaxation model, each circular component suppresses the gain of the opposite component twice as strongly as it suppresses its own gain at cubic order. At the reference parameters, the full saturation equations give two stable circular states and an unstable linear state. Fluctuations can therefore select the sign of the phonon angular momentum and, with it, the sign of the electronic mass. We also calculate how a gain imbalance and a strain-induced splitting affect this selection.

The duration of the inversion determines which part of this evolution can be observed. At the reference point, the small-signal intensity grows by a factor of $e$ in $1.30$~ps, while the measured inversion after a femtosecond pump lasts only a fraction of a picosecond~\cite{Li2012,Gierz2013}. A seeded $G$ phonon could probe the gain during this short interval. For a sustained inversion at a carrier temperature of $1000$~K and a quasi-Fermi level of $250\meV$, the simulated field grows from noise to 95\% of its steady intensity in about $36$--$41$~ps for the specified mode area and noise strength. The resulting circular motion opens a local Dirac-point gap of about $23\meV$.

\section{Model of the inverted Dirac carriers and the $E_{2g}$ phonon}
\label{sec:model}
\subsection{Electrons and the circular phonon components}
We describe the $\pi$ electrons of graphene by a honeycomb lattice with hopping energy $t$ between nearest neighbors. The Bloch Hamiltonian in the basis of the two sublattices $A$ and $B$ is
\begin{equation}
H_0(\bm{k})=\begin{pmatrix}0&-f(\bm{k})\\-f^{*}(\bm{k})&0\end{pmatrix},\quad
f(\bm{k})=t\sum_{j=1}^{3}e^{i\bm{k}\cdot\bm{\delta}_j},
\label{eq:H0}
\end{equation}
where $\bm{\delta}_j$ are the three vectors that connect an $A$ atom to its neighbors, with bond angles $\theta_j=90^\circ$, $210^\circ$, and $330^\circ$. Near the two Dirac points $K$ and $K'$, labeled by $\nu=\pm1$, Eq.~\eqref{eq:H0} reduces to
\begin{equation}
H_\nu(\bm{q})=\hbar v_F(\nu q_x\sigma_x+q_y\sigma_y),\qquad \hbar v_F=\frac{\sqrt3}{2}ta,
\label{eq:dirac}
\end{equation}
where $\sigma_{x,y,z}$ are Pauli matrices and $a$ is the lattice constant. The eigenenergies are $\pm E$ with $E=\hbar v_F|\bm{q}|$, and $\varphi$ denotes the angle of $\bm{q}$.

The $E_{2g}$ phonon is a rigid displacement $\bm{u}=\bm{u}_A-\bm{u}_B$ of one sublattice against the other. It changes the hopping along bond $j$ by $\delta t_j=-(\partial t/\partial d)\,\hat{\bm{\delta}}_j\cdot\bm{u}$. A coherent vibration at the frequency $\omega_0$ with right-handed ($R$) and left-handed ($L$) circular components therefore modulates the hoppings as
\begin{align}
t_j(\tau)
=t\Bigl\{1&+\mathrm{Re}\bigl[\lambda_R e^{-i(\omega_0\tau-\theta_j)}
\nonumber\\
&+\lambda_L e^{-i(\omega_0\tau+\theta_j)}\bigr]\Bigr\},
\label{eq:bonds}
\end{align}
where $\tau$ denotes time and $\lambda_{R,L}$ are complex dimensionless envelopes that reduce to real amplitudes in $\lambda_R\cos(\omega_0\tau-\theta_j)+\lambda_L\cos(\omega_0\tau+\theta_j)$ when their phases vanish. We measure these envelopes by the complex drive energies
\begin{equation}
A_\eta=\tfrac32\,t\,\lambda_\eta,\qquad \eta=R,L,
\label{eq:Adef}
\end{equation}
which set the modulation of $f$ at the Dirac points (Appendix~\ref{app:bonds}). For a coherent state with complex amplitude $\alpha_\eta$ in a mode that covers $N$ unit cells,
\begin{equation}
A_\eta=\bar g\,\frac{\alpha_\eta}{\sqrt N},\qquad
\bar g=\frac{3}{\sqrt2}\,\frac{\partial t}{\partial d}\sqrt{\frac{\hbar}{M_C\omega_0}},
\label{eq:gbar}
\end{equation}
with $M_C$ the mass of a carbon atom. The drive energy is an intensive quantity. It depends only on the number of coherent phonons per unit cell, $|\alpha_\eta|^2/N=|A_\eta/\bar g|^2$.

\subsection{Interband matrix elements}
In the phase convention of Eq.~\eqref{eq:bonds}, the phases of the three bonds at the Dirac point $K$ combine so that the $R$ component rotates the pseudospin in one sense and the $L$ component in the other (Appendix~\ref{app:bonds}),
\begin{align}
H_{\rm ep}(\tau)={}&\left(A_R\sigma_++A_L\sigma_-\right)e^{-i\omega_0\tau}\nonumber\\
&+\left(A_R^{*}\sigma_-+A_L^{*}\sigma_+\right)e^{i\omega_0\tau},
\label{eq:Hep}
\end{align}
with $\sigma_\pm=(\sigma_x\pm i\sigma_y)/2$. At $K'$ the roles of $R$ and $L$ are interchanged. An electron in the valence band state $|v\rangle$ can absorb a phonon ($e^{-i\omega_0\tau}$) to enter the conduction band state $|c\rangle$, while the conjugate $e^{i\omega_0\tau}$ term mediates stimulated emission. With the eigenstates of Eq.~\eqref{eq:dirac} at $K$, $|c\rangle=(1,e^{i\varphi})/\sqrt2$ and $|v\rangle=(1,-e^{i\varphi})/\sqrt2$, the absorption matrix elements $M_R=\langle c|\sigma_+|v\rangle$ and $M_L=\langle c|\sigma_-|v\rangle$ are
\begin{equation}
M_R=-\tfrac12e^{i\varphi},\qquad M_L=\tfrac12e^{-i\varphi}.
\label{eq:M}
\end{equation}
Both components couple to every interband transition with the same strength, $|M_R|=|M_L|=1/2$. They differ by the phase factor $e^{-2i\varphi}$, which winds twice around the Dirac cone. This winding is the pseudospin texture of the Dirac electrons, and it controls the competition of the two components in Sec.~\ref{sec:polarization}. At $K'$ the magnitudes are the same and the winding is reversed. The total coupling of a transition to the positive-frequency field, which we call its Rabi energy, is
\begin{align}
\Omega(\varphi)&=M_RA_R+M_LA_L \nonumber\\
&=\tfrac12\left(A_Le^{-i\varphi}-A_Re^{i\varphi}\right).
\label{eq:Rabi}
\end{align}

\subsection{Equations of motion}
Carrier-carrier scattering thermalizes photoexcited carriers in graphene within tens of femtoseconds \cite{Brida2013,Winzer2013}. We therefore describe the pumped carriers by Fermi functions with a common temperature $T_e$ and with electron quasi-Fermi levels $+\mu$ in the conduction band and $-\mu$ in the valence band \cite{Ryzhii2007}. We define the inversion of an interband transition as the occupation of its upper state minus that of its lower state. For the transition at energy $E$ these distributions give
\begin{equation}
W_0(E)=\tanh\left(\frac{\mu-E}{2k_BT_e}\right).
\label{eq:W0}
\end{equation}
All transitions with $E<\mu$ are inverted. The phonon field depletes the inversion by stimulated emission, and scattering restores it at the rate $\Gamma_r/\hbar$. The interband coherence decays at the fast rate $\gamma_\perp/\hbar$ and follows the field adiabatically. The inversion $w$ of a transition then obeys
\begin{equation}
\hbar\dot w=-\Gamma_r\left[w-W_0(E)\right]-4|\Omega|^2\Lor(E)\,w,
\label{eq:w}
\end{equation}
with the Lorentzian
\begin{equation}
\Lor(E)=\frac{\gamma_\perp}{(2E-\hw)^2+\gamma_\perp^2}.
\end{equation}
The Lorentzian selects the transitions close to the resonance energy $E_r=\hw/2$. In the steady state $w=W_0/(1+S)$ with the saturation parameter $S=4|\Omega|^2\Lor/\Gamma_r$.

Each transition returns energy to component $\eta$ of the field in proportion to $w\,\Lor\,M_\eta^{*}\Omega$. We sum over spin ($g_s=2$), over both valleys, and over momentum, and we include the anharmonic decay of the phonon amplitude at the rate $\kappa$. For a Dirac cone the sum over momentum per unit cell equals $\int E\,dE/(\sqrt3\pi t^2)\int d\varphi/2\pi$. Using $M_R^{*}\Omega=(A_R-A_Le^{-2i\varphi})/4$ and relabeling $\varphi\to-\varphi$ in the angular average gives
\begin{equation}
\hbar\dot A_R=-\hbar\kappa A_R+\frac{\gamma_e}{2}\,\av{\left\langle\frac{A_R-A_Le^{2i\varphi}}{1+S}\right\rangle_{\!\varphi}},
\label{eq:field}
\end{equation}
and the equation for $A_L$ follows by exchanging $R$ and $L$ and replacing $\varphi$ by $-\varphi$. Here $\langle\cdots\rangle_\varphi$ is the average over the angle, and
\begin{equation}
\av{F}=\frac{2}{\pi E_r}\int_0^{E_c}dE\,E\,W_0(E)\,\Lor(E)\,F(E)
\label{eq:avdef}
\end{equation}
is a weighted average over the transition energies. The normalization gives $\av{F}\to W_0(E_r)F(E_r)$ when $\gamma_\perp$ is small. The prefactor is
\begin{equation}
\gamma_e=\frac{g_s\bar g^2\hw}{4\sqrt3\,t^2}
=\frac{9\sqrt3}{16}\,\frac{a^2\hbar^2}{M_C(\hbar v_F)^2}\left(\frac{\partial t}{\partial d}\right)^{2},
\label{eq:gammae}
\end{equation}
and Sec.~\ref{sec:gain} explains its meaning. Table~\ref{tab:params} lists the parameters. We call the set with $\mu=250\meV$, $T_e=1000$~K, and $\gamma_{\rm an}=1.5\icm$ the reference point.

\begin{table}[b]
\caption{Simulation parameters. The coupling follows from the first-principles value $\langle D^2_\Gamma\rangle_F=(9/4)(\partial t/\partial d)^2$ of Ref.~\cite{Piscanec2004}. The phonon linewidths $\gamma_e$ and $\gamma_{\rm an}$ are full widths at half maximum, and $\hbar\kappa=\gamma_{\rm an}/2$. The reference anharmonic linewidth follows Refs.~\cite{Lazzeri2006,Bonini2007}.}
\label{tab:params}
\begin{ruledtabular}
\begin{tabular}{lll}
Quantity & Symbol & Value\\
\hline
Hopping energy & $t$ & $2.8$ eV\\
Lattice constant & $a$ & $2.46$ \AA\\
Phonon energy & $\hw$ & $196\meV$\\
Coupling \cite{Piscanec2004} & $\langle D^2_\Gamma\rangle_F$ & $45.6$ (eV/\AA)$^2$\\
Local coupling energy & $\bar g$ & $0.402$ eV\\
Electronic linewidth & $\gamma_e$ & $9.4\icm$ ($1.17\meV$)\\
Anharmonic linewidth & $\gamma_{\rm an}$ & $1.5$ (also $4$) $\mathrm{cm^{-1}}$\\
Dephasing energy & $\gamma_\perp$ & $20\meV$\\
Refilling energy & $\Gamma_r$ & $20\meV$ (also $10\meV$)\\
Energy cutoff & $E_c$ & $1$ eV\\
\end{tabular}
\end{ruledtabular}
\end{table}

\section{Landau damping sign reversal by population inversion}  
\label{sec:gain}

For a weak field $S\to0$, and Eq.~\eqref{eq:field} becomes $\hbar\dot A_\eta=(G_0-\hbar\kappa)A_\eta$ with the linear gain
\begin{equation}
G_0=\frac{\gamma_e}{2}J,\qquad J=\av{1}.
\label{eq:G0}
\end{equation}
The gain is the same for both circular components. For small $\gamma_\perp$ the factor $J$ equals the inversion at resonance, $J=W_0(\hw/2)$.

Equation~\eqref{eq:G0} contains the known damping of the $G$ phonon as a special case. In equilibrium with the Fermi level at the Dirac point, the transitions at $E_r$ absorb, $W_0=-\tanh(\hw/4k_BT)$, and the electrons damp the phonon. The electronic contribution to the full width at half maximum (FWHM) of the phonon line is twice the amplitude damping rate in energy units. In the narrow-line limit this gives
\begin{equation}
\gamma_{\rm el}=-\gamma_eJ\;\xrightarrow{\gamma_\perp\to0}\;\gamma_e\tanh\left(\frac{\hw}{4k_BT}\right).
\label{eq:landau}
\end{equation}
This expression is the Landau damping of Lazzeri and Mauri \cite{LazzeriMauri2006,Bonini2007}, and Eq.~\eqref{eq:gammae} coincides with their formula for the linewidth \cite{Lazzeri2006}. With the coupling of Table~\ref{tab:params} we obtained $\gamma_e=9.4\icm$. The first-principles value is $11.0\icm$ and the measured value is about $11.5\icm$ \cite{Lazzeri2006,Bonini2007}. The difference comes from the Fermi velocity of our tight-binding bands, and it makes our gain a conservative estimate.

\begin{figure}[t]
\includegraphics[width=\linewidth]{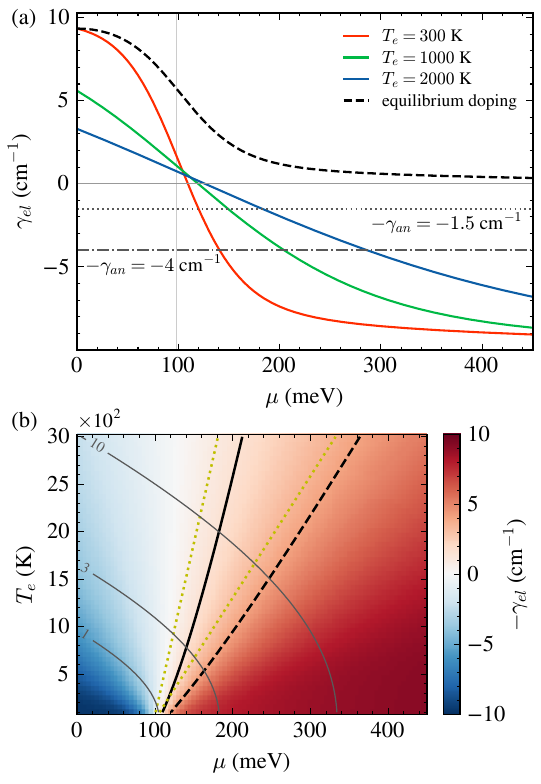}
\caption{Sign reversal of the Landau damping. (a) Electronic contribution $\gamma_{\rm el}$ to the linewidth (FWHM) of the $E_{2g}$ phonon versus the quasi-Fermi level $\mu$ of electrons and holes, for three carrier temperatures. Negative values mean gain. The dashed curve shows equilibrium doping with a single Fermi level at 300~K, which only blocks the damping. Horizontal lines mark $-\gamma_{\rm an}$ for the two anharmonic linewidths of Table~\ref{tab:params}, and the vertical line marks $\hw/2$. (b) Electronic gain $-\gamma_{\rm el}$ versus $\mu$ and $T_e$. Black lines are the thresholds for $\gamma_{\rm an}=1.5\icm$ (solid) and $4\icm$ (dashed). Dotted lines show Eq.~\eqref{eq:muth}. Gray contours give the carrier density in units of $10^{12}\,\mathrm{cm^{-2}}$.}
\label{fig:gain}
\end{figure}

The same expression shows the effect of a population inversion. Doping in equilibrium moves a single Fermi level and can only block the transitions, so $\gamma_{\rm el}$ decreases to zero \cite{Pisana2007,Yan2007}. Two separate quasi-Fermi levels make $W_0(E_r)$ positive, and $\gamma_{\rm el}$ becomes negative [Fig.~\ref{fig:gain}(a)]. The electron-hole channel then amplifies the phonon. A first-principles study of photoexcited graphene found the same change of sign \cite{Girotto2023}.

The total linewidth is $\gamma_{\rm el}+\gamma_{\rm an}$, where $\gamma_{\rm an}$ is the anharmonic part. The phonon field grows when this sum is negative. For small $\gamma_\perp$ this condition reads
\begin{equation}
\tanh\left(\frac{\mu-\hw/2}{2k_BT_e}\right)>\frac{\gamma_{\rm an}}{\gamma_e},
\label{eq:threshold}
\end{equation}
or, solved for the quasi-Fermi level,
\begin{equation}
\mu>\mu_{\rm th}=\frac{\hw}{2}+2k_BT_e\,\mathrm{artanh}\left(\frac{\gamma_{\rm an}}{\gamma_e}\right).
\label{eq:muth}
\end{equation}
Only the anharmonic part of the measured linewidth counts as loss in Eq.~\eqref{eq:threshold}. The electronic part is the gain medium itself, and counting it a second time as loss would overestimate the threshold severalfold. Because $\gamma_{\rm an}$ is much smaller than $\gamma_e$ in graphene, the required inversion is modest. It is $W_0(E_r)>0.16$ for $\gamma_{\rm an}=1.5\icm$ and $W_0(E_r)>0.42$ for a pessimistic value of $4\icm$ that allows for extrinsic broadening.

Figure~\ref{fig:gain}(b) maps the gain for $\gamma_\perp=20\meV$. At $T_e=1000$~K the threshold was $\mu_{\rm th}=148.54\meV$, which corresponds to $3.93\times10^{12}\,\mathrm{cm^{-2}}$ carriers of each type. Equation~\eqref{eq:muth} gives $125.66\meV$. The finite dephasing raised the threshold because it mixes in transitions with a smaller inversion. For $\gamma_{\rm an}=4\icm$ the threshold moved to $204.29\meV$, compared with $176.07\meV$ in the narrow-line limit. Experiments and microscopic calculations report transient inversions that extend to carrier energies of 200 to 250~meV \cite{Li2012,Gierz2013,Winzer2013}. At the reference point the gain was $G_0=0.347\meV$ and the loss was $\hbar\kappa=0.093\meV$.

\section{Selection of circular polarization}
\label{sec:polarization}

\subsection{Mode competition at third order}
Above threshold the field grows until it saturates the inversion. We first expand Eq.~\eqref{eq:field} to third order in the amplitudes with $1/(1+S)\approx1-S$. By Eq.~\eqref{eq:Rabi} the saturation parameter is $S=\Lor\,|A_R-A_Le^{2i\varphi}|^2/\Gamma_r$. The angular average keeps only the terms that do not depend on $\varphi$ (Appendix~\ref{app:angular}),
\begin{align}
&\left\langle\left(A_R-A_Le^{2i\varphi}\right)\left|A_R-A_Le^{2i\varphi}\right|^2\right\rangle_\varphi\nonumber\\
&\qquad=A_R\left(|A_R|^2+2|A_L|^2\right).
\label{eq:angular}
\end{align}
The two components therefore obey
\begin{align}
\hbar\dot A_R&=A_R\left[g-B\left(|A_R|^2+2|A_L|^2\right)\right],\nonumber\\
\hbar\dot A_L&=A_L\left[g-B\left(|A_L|^2+2|A_R|^2\right)\right],
\label{eq:lamb}
\end{align}
with the net gain $g=G_0-\hbar\kappa$ and $B=\gamma_e\av{\Lor}/(2\Gamma_r)$. Equations~\eqref{eq:lamb} have the form of Lamb's theory for two competing laser modes \cite{Lamb1964,Sargent1974}. Each component saturates its own gain with the coefficient $B$ and the gain of the other component with the coefficient $2B$. For massless Dirac electrons the ratio of 2 follows from an isotropic angular average. Changes in the energy distribution or linewidths enter the common coefficient $B$. An angularly anisotropic inversion can retain additional harmonics and change the ratio.

A ratio larger than one means strong coupling, in which one mode suppresses the other \cite{Sargent1974}. Equations~\eqref{eq:lamb} have three kinds of steady states for $g>0$ and $B>0$. The state without a field is unstable. In a circular state, $|A_R|^2=g/B$ and $A_L=0$, a small left-handed admixture changes at the rate $(g-2B|A_R|^2)/\hbar=-g/\hbar$ and decays. The two circular states are stable. In the linearly polarized state, $|A_R|^2=|A_L|^2=g/3B$, the difference of the two intensities grows at the rate $2g/3\hbar$, so this state is a saddle point. Its total intensity $2g/3B$ is smaller than that of a circular state.

\subsection{Physical picture and full saturation}

\begin{figure*}[t]
\includegraphics[width=\textwidth]{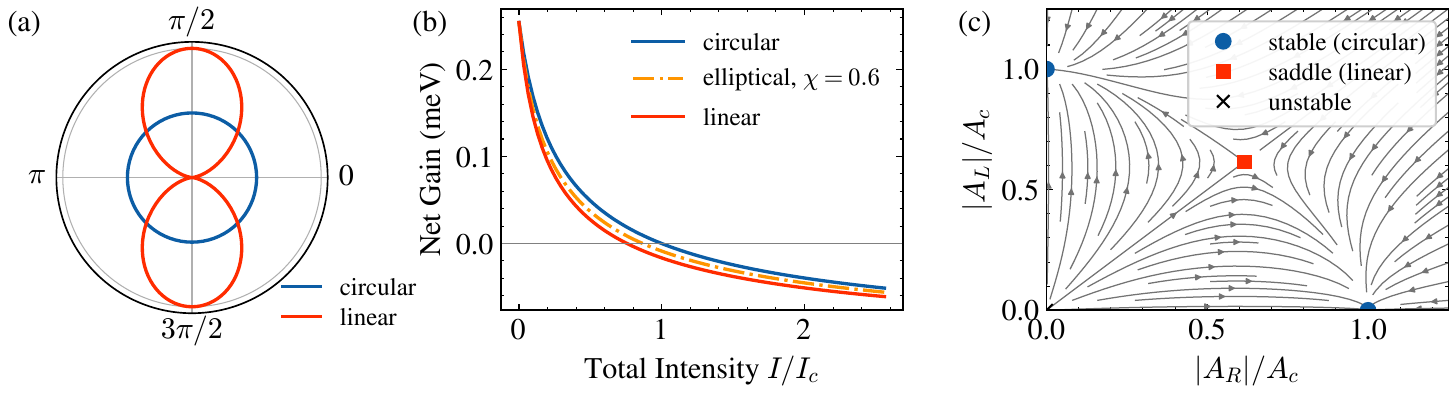}
\caption{Selection of circular polarization. (a) Squared Rabi energy around the Dirac cone, plotted as $4|\Omega(\varphi)|^2/I$ for circular and linear fields of equal total intensity $I$, from Eq.~\eqref{eq:Rabi}. (b) Net gain versus total intensity $I=|A_R|^2+|A_L|^2$ for three polarizations at the reference point, computed from Eq.~\eqref{eq:field} without expansion. The chirality $\chi$ is defined in Sec.~\ref{sec:handedness}, and $I_c$ is the steady intensity of the circular state. (c) Flow of the two amplitudes in units of the circular steady amplitude $A_c$. The circular states are stable, the linear state is a saddle point, and the state without a field is unstable.}
\label{fig:polarization}
\end{figure*}

The origin of the factor of 2 is geometric. By Eq.~\eqref{eq:Rabi} a circular field gives $|\Omega|^2=|A|^2/4$ at every angle $\varphi$. A linear field with the same total intensity gives $|\Omega|^2=(|A|^2/2)\sin^2(\varphi-\varphi_0)$, where $\varphi_0$ depends on the direction of the polarization [Fig.~\ref{fig:polarization}(a)]. Each interband transition thus responds like a linear oscillator whose axis rotates with the direction of the momentum. A circular vibration drives all of these oscillators equally. A linear vibration drives the oscillators along one axis twice as hard and leaves those along the perpendicular axis idle. The idle oscillators keep their full inversion and amplify the missing circular component, which destabilizes the linear state.

At fixed energy and total field intensity, the angular mean of $S$ is the same for every polarization. Since $S/(1+S)$ is concave, its angular mean is largest for a circular field, which gives the same $S$ at every angle. For an inverted transition this maximizes the emitted power. The energy integral also contains absorbing transitions, for which $W_0(E)<0$ and the contribution has the opposite sign. Comparing the total gain therefore requires the energy integration in Eq.~\eqref{eq:field}.

For a probe amplitude of $0.10\meV$, the full equation gives a cross-to-self saturation ratio of $1.99998$, consistent with the cubic limit. At the reference point the circular state has the largest net gain of the three polarizations over the intensities plotted in Fig.~\ref{fig:polarization}(b). The linear steady state has 75.7\% of the circular intensity. An antisymmetric amplitude perturbation at the linear state grows at $0.1136\meV/\hbar$, while a weak admixture of the opposite handedness at the circular state decays at $0.0645\meV/\hbar$. The flow in Fig.~\ref{fig:polarization}(c) shows the two stable circular states and the linear saddle. We also tested all combinations of $\mu=(160,250,400)\meV$, $T_e=(300,1000,2000)$~K, $\gamma_{\rm an}=(0.5,1.5,4)\icm$, and $\Gamma_r=(5,20,50)\meV$. Of the 81 parameter sets, 69 were above threshold. Radial and opposite-handed amplitude perturbations decayed at the circular solution in each of those 69 cases.

\subsection{Effect of angular carrier relaxation}

The factor of 2 in Eqs.~\eqref{eq:lamb} relies on angular spectral hole burning in Eq.~\eqref{eq:w}, where a linear vibration depletes transitions along one momentum axis while leaving perpendicular transitions inverted. In a real graphene sample, elastic impurity scattering and noncollinear carrier-carrier scattering also relax the angular anisotropy of the carrier distribution toward its angular mean $\langle w\rangle_\varphi$ at a momentum-relaxation rate $\Gamma_{\rm ang}/\hbar$. Including this process modifies Eq.~\eqref{eq:w} to
\begin{equation}
\hbar\dot w=-\Gamma_r\left[w-W_0(E)\right]-\Gamma_{\rm ang}\left(w-\langle w\rangle_\varphi\right)-4|\Omega|^2\Lor(E)\,w.
\label{eq:w_ang}
\end{equation}
To first order in $|\Omega|^2$, the steady-state depletion $\delta w=w-W_0$ separates into an isotropic part ($m=0$) and an angularly modulated part ($m=\pm2$) that follows the $e^{\pm2i\varphi}$ harmonics of $|\Omega(\varphi)|^2$. Because $\Gamma_{\rm ang}$ leaves the isotropic component unchanged while damping the $m=\pm2$ harmonics alongside $\Gamma_r$, the two parts relax at the rates $\Gamma_r$ and $\Gamma_r+\Gamma_{\rm ang}$, respectively. Substituting this expansion into the angular average of Eq.~\eqref{eq:field} generalizes Eqs.~\eqref{eq:lamb} to
\begin{align}
\hbar\dot A_R&=A_R\left[g-B\left(|A_R|^2+C|A_L|^2\right)\right],\nonumber\\
\hbar\dot A_L&=A_L\left[g-B\left(|A_L|^2+C|A_R|^2\right)\right],
\label{eq:lamb_ang}
\end{align}
with the cross-to-self saturation ratio
\begin{equation}
C=1+\frac{\Gamma_r}{\Gamma_r+\Gamma_{\rm ang}}.
\label{eq:Cratio}
\end{equation}
For any finite $\Gamma_{\rm ang}$, the ratio remains strictly larger than unity ($1<C\le2$), so the circular states stay stable and the linear state stays a saddle point. Fast angular relaxation weakens the mode competition rather than eliminating it. In the cubic limit, the decay rate of an opposite-handed perturbation at a circular state becomes $(C-1)g/\hbar$, the instability rate of the linear state becomes $2g(C-1)/[(C+1)\hbar]$, and the bistable bias window of Sec.~\ref{sec:handedness} narrows from $|h|<g/3$ to $|h|<g(C-1)/(C+1)$. In the extreme limit $\Gamma_{\rm ang}\gg\Gamma_r$, the inversion becomes fully isotropic, $C\to1$, and circular and linear polarizations become marginally degenerate.

\section{Spontaneous selection of handedness}
\label{sec:handedness}

\subsection{Symmetry breaking from noise}

For an isotropic inversion that is equal in the two valleys, Eq.~\eqref{eq:field} is invariant under exchange of $R$ and $L$ after angular averaging. The pump and damping make the dynamics irreversible. Time reversal here refers to the ordered lattice motion. Reversing the motion changes the sign of its angular momentum and exchanges the two circular states. A single realization selects one of this pair even when the pump supplies no helicity.

\begin{figure*}[t]
\includegraphics[width=\textwidth]{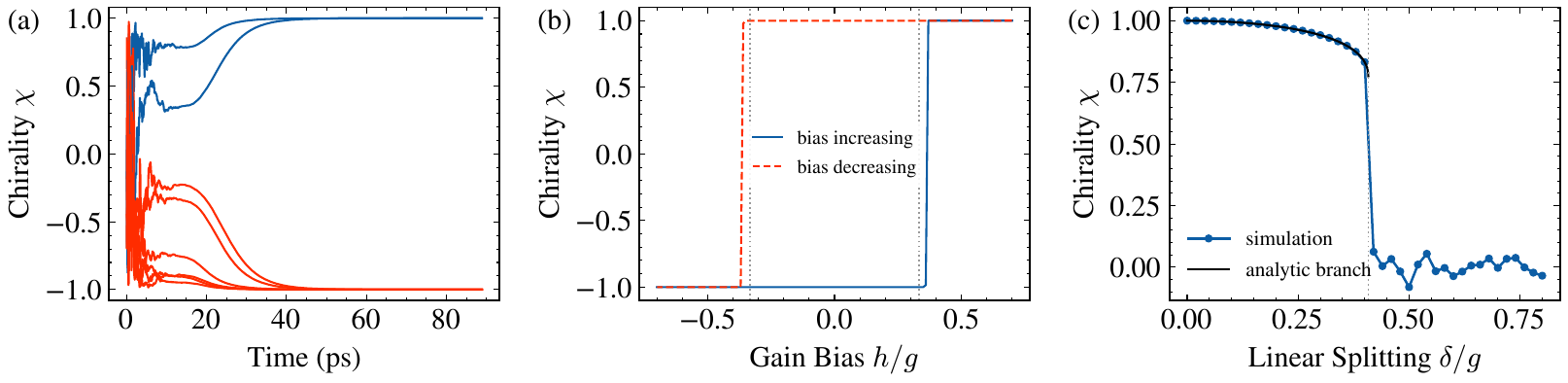}
\caption{Spontaneous handedness. (a) Chirality $\chi$ versus time for eight noise realizations of Eq.~\eqref{eq:field} at the reference point, starting from zero field. (b) Chirality during a slow sweep of a gain bias $h$ in the third-order model. Dotted lines mark the stability limits $h=\pm g/3$ of Eq.~\eqref{eq:window}. (c) Time-averaged chirality in the same third-order model versus the linear splitting $\delta$ caused by strain. Symbols show the time average over the second half of each run. The solid line is the stationary branch of Eq.~\eqref{eq:strainbranch}, and the dotted line marks $\delta_c=g/\sqrt6$.}
\label{fig:handedness}
\end{figure*}

To seed the field, we added independent complex Gaussian white noise to the two components of Eq.~\eqref{eq:field}. We used a mode area of $10\,\mu\mathrm{m}^2$ ($N=1.9\times10^8$ cells) and a phenomenological noise strength $D=\hbar\kappa\bar g^2/N$. In the time variable $s=\tau/\hbar$, each real quadrature of the noise increment has variance $D\,\Delta s$, so $\langle|\Delta A_\eta^{\rm noise}|^2\rangle=2D\,\Delta s$. A microscopic spontaneous-emission strength would require the fluctuations of the inverted carriers. Starting from zero field, we followed the chirality
\begin{equation}
\chi=\frac{|A_R|^2-|A_L|^2}{|A_R|^2+|A_L|^2}
\end{equation}
for eight runs at the reference point [Fig.~\ref{fig:handedness}(a)]. Every run ended with $1-|\chi|<10^{-5}$. Two runs chose $R$ and six chose $L$. In 400 runs of the cubic model, 199 chose $R$. These counts are consistent with the equal probabilities implied by exchange symmetry and unbiased noise. The small-signal intensity has an e-folding time $\hbar/(2g)=1.30$~ps. With the mode area and noise strength specified above, the eight trajectories first reached 95\% of the steady circular intensity after 35.8 to 40.9~ps.

\subsection{Hysteresis under a weak bias}

A weak asymmetry between the two components acts on the handedness as a magnetic field acts on a ferromagnet. We represent it by a gain difference, $g\to g+h$ for $R$ and $g\to g-h$ for $L$ in Eqs.~\eqref{eq:lamb}. The $R$ state then has $|A_R|^2=(g+h)/B$, and a small $L$ admixture changes at the rate $[(g-h)-2(g+h)]/\hbar=-(g+3h)/\hbar$. The $R$ state is stable for $h>-g/3$ and, by symmetry, the $L$ state is stable for $h<g/3$. Both states are stable in the window
\begin{equation}
|h|<\frac{g}{3},
\label{eq:window}
\end{equation}
where the state of the system depends on its history. A slow sweep of the bias traced a hysteresis loop [Fig.~\ref{fig:handedness}(b)]. The switching occurred at $|h|/g=0.37$, slightly beyond the limit of $1/3$, because the new state needs time to grow from noise at a finite sweep rate.

At the reference point the circular amplitude from the cubic equation is $22.22\meV$, while the full saturation equation gives $A_c=49.08\meV$. The latter gives $S(E_r)=A_c^2/(\Gamma_r\gamma_\perp)=6.02$, outside the weak-saturation regime. To obtain the static stability limit at this point, we add $+hA_R$ and $-hA_L$ to the full field equations. Let $f_R$ and $f_L$ denote their unbiased right-hand sides in energy units, and let $G_{\rm circ}(a)=(\gamma_e/2)\av{(1+a^2\Lor/\Gamma_r)^{-1}}$ denote the circular-state gain [Eq.~\eqref{eq:steady} below]. A pure $R$ state of amplitude $a>0$ satisfies $h=\hbar\kappa-G_{\rm circ}(a)$. Its transverse growth rate is
\begin{equation}
\hbar\lambda_\perp=\lim_{\epsilon\to0}
\frac{\mathrm{Re}\, f_L(a,\epsilon)}{\epsilon}-h,
\label{eq:biasfull}
\end{equation}
where the probe amplitude $\epsilon$ is real. This rate vanishes at $a=37.63\meV$ and $h/g=-0.1455$. Exchange symmetry gives $h/g=+0.1455$ for the $L$ branch. Figure~\ref{fig:handedness}(b) shows the finite-rate sweep of the cubic model. The switching bias during a sweep of the full model remains to be determined.

A bias applied during build-up favors the faster-growing component. Once the field has settled on a branch, it can retain its handedness as the bias changes within the bistable window. A circular seed can also favor a handedness. Two weak pulses with crossed linear polarizations separated by a quarter period provide one possible seed through impulsive excitation \cite{Ishioka2008}. In a Dirac material with a gap $\Delta$, a circularly polarized pump can invert the two valleys unequally \cite{Xiao2007}. On the resonance ring, the model gives $h/G_0=\zeta_W\zeta_M$, where $\zeta_W$ is the relative difference of the valley inversions and $\zeta_M=2x/(1+x^2)$, with $x=\Delta/\hw$, is the relative difference of the squared matrix elements.

\subsection{Tolerance to strain}

Uniaxial strain lifts the degeneracy of the two linear polarizations by a splitting $\delta$ \cite{Mohiuddin2009} and favors linear motion. It adds the terms $-i(\delta/2)A_L$ and $-i(\delta/2)A_R$ to the first and second lines of Eqs.~\eqref{eq:lamb}. The steady states of the extended equations follow in closed form (Appendix~\ref{app:strain}). The circular states survive with a reduced chirality,
\begin{equation}
\chi=\pm\sqrt{3-\frac{2}{u}},\qquad 2(3u-2)(1-u)=\left(\frac{\delta}{g}\right)^{2},
\label{eq:strainbranch}
\end{equation}
where $u$ is the larger root of the second equation. These states disappear at
\begin{equation}
\delta_c=\frac{g}{\sqrt6},
\label{eq:deltac}
\end{equation}
where $|\chi|=\sqrt{3/5}\approx0.77$. In the cubic simulation, the first sampled point beyond this fold was $\delta/g=0.42$ [Fig.~\ref{fig:handedness}(c)]. Beyond the fold, the cubic trajectories oscillated between the two handednesses and their mean chirality was close to zero.

The full saturation equation gives a smaller splitting at the reference point. Following the stationary branch connected to the circular state at $\delta=0$ gives a fold at $\delta=0.04250\meV=0.3428\icm$ (Appendix~\ref{app:strain}). Using the measured splitting of $20.9\icm$ per percent of uniaxial strain \cite{Mohiuddin2009}, the branch ends at 0.0164\% strain. Extrapolating the cubic result to the same point gives $0.8355\icm$, or 0.0400\%. The full-model fold places an upper bound on the strain for this stationary chiral branch. A dynamical instability could occur earlier, and the motion beyond the fold requires a separate stability and time-evolution calculation.

\begin{figure*}[t]
\includegraphics[width=\textwidth]{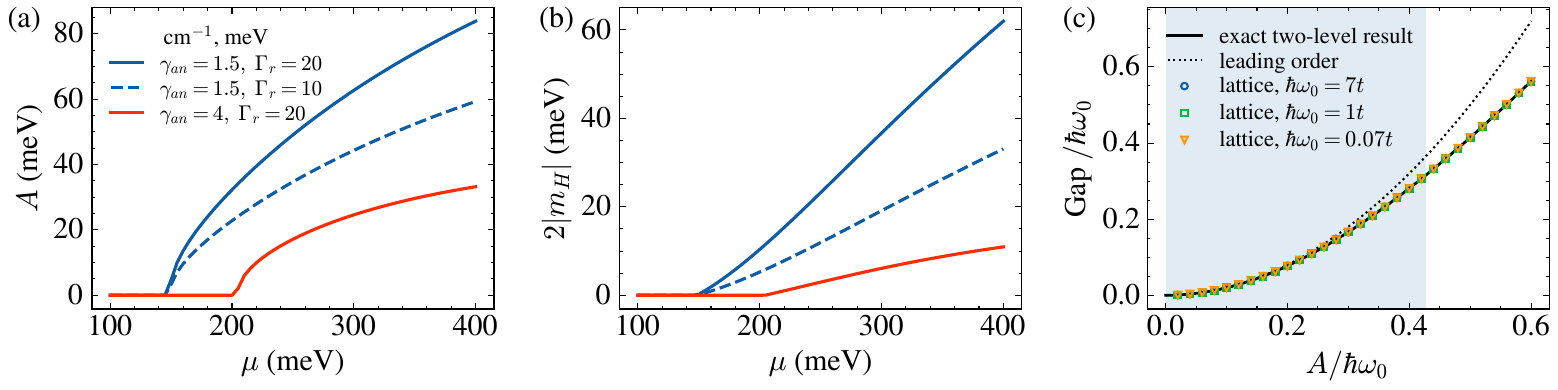}
\caption{Self-generated drive and gap at $T_e=1000$~K. (a) Steady amplitude $A$ of the circular state versus the quasi-Fermi level, from Eq.~\eqref{eq:steady}, for the anharmonic linewidths and refilling energies of Table~\ref{tab:params}. (b) Gap at the Dirac point from Eq.~\eqref{eq:gap}. (c) Gap at the Dirac point of the driven lattice model, Eq.~\eqref{eq:bonds}, from the exact propagator (symbols) for three ratios $\hw/t$, compared with Eq.~\eqref{eq:gap} (solid line) and its leading term (dotted line). The shaded band marks the range reached in panel~(a), $0\leq A/(\hw)\leq0.428$.}
\label{fig:mass}
\end{figure*}

\section{Haldane mass generation}
\label{sec:mass}
\subsection{Steady amplitude}

For a circular field $S=|A|^2\Lor/\Gamma_r$ does not depend on the angle, and Eq.~\eqref{eq:field} gives the steady amplitude from
\begin{equation}
\frac{\gamma_e}{2}\av{\frac{1}{1+|A|^2\Lor/\Gamma_r}}=\hbar\kappa.
\label{eq:steady}
\end{equation}
For small $\gamma_\perp$ the left side equals $G_0(1+|A|^2/\gamma_\perp\Gamma_r)^{-1/2}$, so that
\begin{equation}
|A|^2\approx\gamma_\perp\Gamma_r\left[\left(\frac{G_0}{\hbar\kappa}\right)^{2}-1\right].
\label{eq:Aest}
\end{equation}
The product of the two electronic rates and the ratio of gain to loss set the amplitude. Equation~\eqref{eq:Aest} gave $72\meV$ at the reference point, and the numerical solution of Eq.~\eqref{eq:steady} gave $A=49\meV=0.25\,\hw$ [Fig.~\ref{fig:mass}(a)]. The estimate is too large because the broadened resonance reaches transitions with a smaller inversion. The numerical amplitude corresponds to a bond modulation $\lambda=0.012$, to a displacement of $0.73$~pm (0.5\% of the bond length), and to $0.015$ coherent phonons per unit cell. A slower refilling, $\Gamma_r=10\meV$, gave $35\meV$, and the pessimistic loss $\gamma_{\rm an}=4\icm$ gave $17\meV$.

\subsection{Gap at the Dirac point}

At the Dirac point $K$ the Hamiltonian $H_0$ vanishes, and the field of Eq.~\eqref{eq:Hep} with $A_L=0$ acts as $H(\tau)=A(e^{-i\omega_0\tau}\sigma_++e^{i\omega_0\tau}\sigma_-)$. The transformation to a frame that rotates with the drive, $|\psi\rangle=e^{-i\omega_0\tau\sigma_z/2}|\tilde\psi\rangle$, removes the time dependence and gives
\begin{equation}
\tilde H=A\sigma_x-\frac{\hw}{2}\sigma_z.
\end{equation}
The eigenvalues of $\tilde H$ are $\pm\frac12[(\hw)^2+4A^2]^{1/2}$. The return to the original frame shifts them by $\mp\hw/2$, which leaves two quasienergies separated by
\begin{equation}
2|m_H|=\sqrt{(\hw)^2+4A^2}-\hw\approx\frac{2A^2}{\hw}.
\label{eq:gap}
\end{equation}
At $K'$ the drive rotates in the opposite sense, and the mass term has the opposite sign in the basis of Eq.~\eqref{eq:dirac}. A mass that is odd in the valley index is a Haldane mass \cite{Haldane1988,Yao2026}. Its sign reverses with the handedness of the phonon.

Equation~\eqref{eq:gap} contains no reference to the bandwidth. We checked it against the exact propagator of the driven lattice model for $\hw/t=7$, $1$, and $0.07$, where the last value is that of graphene. The largest deviation was $1.7\times10^{-5}\,\hw$ for $A\le0.6\,\hw$ [Fig.~\ref{fig:mass}(c)]. The leading term $2A^2/\hw$ exceeds the exact gap by 6\% at the reference point.

At $\mu=250\meV$ and $T_e=1000$~K, the reference amplitude $A=49.08\meV$ gives $2|m_H|=23.21\meV$ [Fig.~\ref{fig:mass}(b)]. Halving the refilling energy to $\Gamma_r=10\meV$ reduces the gap to $11.93\meV$. Keeping $\Gamma_r=20\meV$ and increasing the loss to $\gamma_{\rm an}=4\icm$ gives $2.98\meV$. With this larger loss, raising $\mu$ to $400\meV$ gives $10.95\meV$.

\subsection{Chern numbers of the two states}

\begin{figure*}[t]
\includegraphics[width=\textwidth]{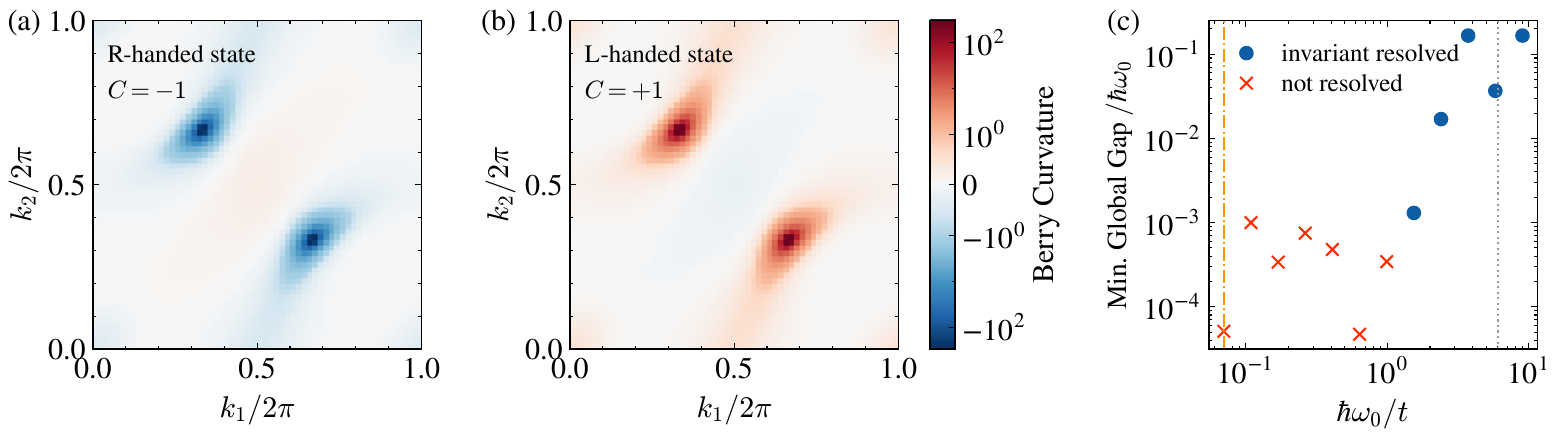}
\caption{Floquet topology for the two handednesses. (a), (b) Berry curvature of the lower band for right- and left-handed phonons, respectively, at $\lambda=0.4$ and $\hw=7t$. The axes are reduced reciprocal coordinates. The color scale gives the plaquette Berry flux divided by $2\pi$ and by the plaquette area in these coordinates. Its integral over the unit square is the per-spin Chern number. (c) Smaller of the gaps at zero quasienergy and at the Floquet-zone edge, minimized over the sampled Brillouin zone and divided by $\hw$, for the right-handed drive at fixed $A/(\hw)=0.3$. Circles pass the two-mesh resolution test of Appendix~\ref{app:numerics}, and crosses fail it. The dotted line marks the undriven bandwidth $6t$. The dash-dotted line marks the graphene phonon energy.}
\label{fig:topology}
\end{figure*}

A local gap at $K$ and $K'$ does not determine whether the lower Floquet band is isolated over the Brillouin zone. We first consider a high-frequency benchmark with $\hw=7t$, above the undriven bandwidth $6t$, and a circular hopping modulation $\lambda=0.4$. The bands are separated throughout the zone for these parameters. The plaquette calculation \cite{Fukui2005}, with the Bloch boundary conditions of Appendix~\ref{app:numerics}, gives the lower band $C_R=-1$ for the right-handed state and $C_L=+1$ for the left-handed state [Figs.~\ref{fig:topology}(a) and \ref{fig:topology}(b)]. Both integers persist on meshes of $24^2$, $36^2$, $60^2$, $90^2$, and $120^2$ points. They are band Chern numbers per spin. In this off-resonant regime their difference gives two net chiral interface modes per spin between domains of opposite handedness.

Figure~\ref{fig:topology}(c) scans frequency at fixed $A/(\hw)=0.3$, so Eq.~\eqref{eq:Adef} requires $\lambda=0.2\,\hw/t$ at every point. Five of the twelve frequencies pass the mesh test. At $\hw=9t$ the lower band has $C_R=-1$ and the smaller global gap is $0.16618\,\hw$ on the $90^2$ mesh ($0.16619\,\hw$ on a $120^2$ mesh). The two highest frequencies in the scan, $\hw/t=5.79$ and 9, require $\lambda=1.158$ and 1.8, respectively. A hopping then changes sign during a cycle. These two points are benchmarks of the lattice Hamiltonian outside its small-displacement interpretation.

At the graphene frequency $\hw=0.07t$, repeated band folding produces closely spaced multiphoton resonances. The sampled minimum gap is about $5.12\times10^{-5}\,\hw$. The computed lower-band integers on the $60^2$, $90^2$, and $120^2$ meshes are $-10$, $-22$, and $-18$, respectively. This lack of convergence precludes a Chern-number assignment for graphene from the present calculation. The local Dirac-point gap in Fig.~\ref{fig:mass} remains resolved. A Hall response also depends on the occupations of the driven bands.

\section{Discussion}
\label{sec:discussion}

\subsection{Pump conditions and observable signatures}

The coherent phonon at the reference point dissipates the power
\begin{equation}
P_{\rm ph}=\frac{2\kappa\,\hw}{A_{\rm uc}}\left|\frac{A}{\bar g}\right|^{2}=2.5\times10^{5}\ \mathrm{W\,cm^{-2}}
\end{equation}
through anharmonic decay, where $A_{\rm uc}$ is the unit-cell area. If each absorbed pump photon supplies one phonon to the coherent mode, a $0.8$~eV pump requires an absorbed power density of $P_{\rm ph}(0.8~\mathrm{eV})/(\hw)\simeq1.03\times10^{6}\,\mathrm{W\,cm^{-2}}$. The pump power also depends on conversion efficiency and on competing relaxation processes that deplete the inversion. For scale, 30~ps at that power corresponds to an absorbed fluence of $31\,\mu\mathrm{J\,cm^{-2}}$, or an incident fluence of about $1.35\,\mathrm{mJ\,cm^{-2}}$ if the absorbance is 2.3\% \cite{Nair2008}. This pulse is shorter than the 35.8 to 40.9~ps required for the eight simulated trajectories to reach 95\% of the steady intensity.

After a femtosecond pump the observed inversion decays within 0.1 to 0.3~ps \cite{Li2012,Gierz2013,Winzer2013}. To realize the steady drive, the pump and carrier relaxation must maintain an above-threshold inversion throughout build-up. Its lifetime can depend on the dielectric and photonic environment \cite{Jago2015}. A shorter inversion can still be tested through the gain of a seeded phonon. The following measurements probe different stages of this process.

(i) A coherent $G$ phonon launched by a short pulse \cite{Ishioka2008} should grow during the inversion. If the rates remain constant over 0.3~ps, the reference net gain increases its intensity by 26\%, and the equilibrium damping of $13\icm$ would reduce it by 52\%.

(ii) The $G$ line in time-resolved Raman spectra should narrow below its anharmonic width as the inversion approaches the threshold $\gamma_e J=\gamma_{\rm an}$.

(iii) Polarization-resolved reflectivity could test whether a sustained inversion produces a circular vibration with pulse-to-pulse changes in handedness. Sweeping a controlled bias in both directions would test for memory and measure a switching threshold, as illustrated for the cubic model in Fig.~\ref{fig:handedness}(b).

(iv) Time-resolved photoemission should show the gap of Eq.~\eqref{eq:gap} at the Dirac point and a Rabi splitting $2|\Omega|=A$ at the energies $\pm\hw/2$.

(v) The chiral lattice motion allows an anomalous Hall response that changes sign with handedness. If the Berry curvature is concentrated near the two Dirac points and its occupation weight is approximated by the inverted distribution at $E=0$, the Dirac contribution is $\sigma_{xy}^{\rm Dirac}\approx-2C_{\rm D}(e^2/h)\tanh[\mu/(2k_BT_e)]$. Here $C_{\rm D}=\mp1$ denotes the signed sum of the two massive-cone contributions per spin for $R$ and $L$, respectively, and the prefactor 2 counts spin. Inverted occupations reverse the sign relative to filled lower cones with the same mass. Resonantly dressed states near $\pm\hw/2$ also contribute. A quantitative conductivity for graphene requires their nonequilibrium Floquet occupations \cite{Rudner2020,McIver2020}.

\subsection{Limitations}

Four assumptions limit the present results. First, we kept $\mu$ and $T_e$ fixed. In a complete description the pump, Auger processes, and the stimulated emission determine both, and the emission lowers $\mu$ as the field grows. Second, we considered one spatial mode. Other wave vectors can also participate in the gain. A spatially resolved model is needed to determine whether a large pumped area breaks into domains of opposite handedness. Third, the $A_1'$ phonon at the $K$ point couples roughly twice as strongly to the Dirac electrons ($\langle D_K^2\rangle_F\approx 2\langle D_\Gamma^2\rangle_F$~\cite{Piscanec2004}) and also gains from the inversion, although its anharmonic linewidth is correspondingly larger~\cite{Bonini2007}. Because the threshold depends on the ratio of anharmonic loss to electronic coupling, a joint calculation is needed to determine which mode reaches threshold first. A coherent $K$-point phonon would form a time-periodic Kekul\'e distortion, which deserves a separate study. Fourth, we treated saturation with a single energy-refilling rate, neglected angular momentum relaxation in the full-model trajectories (Sec.~\ref{sec:polarization}), and kept only the dissipative Lorentzian part of the electronic self-energy. The far wings of the Lorentzian overestimate the coupling to distant transitions, which lowers our gain, while the omitted dispersive part (the nonadiabatic Kohn-anomaly shift~\cite{LazzeriMauri2006,Pisana2007}) drops out of amplitude stability at zero strain but can introduce nonlinear frequency pulling under uniaxial strain.

\section{Conclusions}
\label{sec:conclusions}

The electronic channel that damps the $G$ phonon in equilibrium can amplify it under population inversion. In the narrow-line limit the threshold is $W_0(\hw/2)>\gamma_{\rm an}/\gamma_e\simeq0.16$ for the reference linewidths. Including $20\meV$ dephasing gives a threshold of $\mu=148.54\meV$ at 1000~K. For an isotropic inversion, the Dirac interband matrix elements give a cubic cross-to-self saturation ratio of 2. The full field equations support stable right- and left-handed circular states. Unbiased noise selects between their time-reversed lattice trajectories. Observing this selection requires that the inversion persist through build-up.  The circular phonon then supplies a Floquet drive whose mass changes sign with the selected handedness. At the reference point the local gap is $23.21\meV$. At the same quasi-Fermi level it falls to $11.93\meV$ for slower refilling or $2.98\meV$ for larger anharmonic loss. The high-frequency benchmark gives opposite band Chern numbers per spin. At graphene's phonon frequency the global invariant remains unresolved, and the predicted local gap provides a direct target for time-resolved photoemission. Competition with the $K$-point phonon and the spatial extent of a single-handed domain are open questions worth investigating in the future.

\begin{acknowledgments}
We thank QuasiLab and Mahameru BRIN for their minicluster and HPC facilities.  S.S. is supported by a research assistantship and Degree-by-Research scholarship from the BRIN Directorate for Talent Management.
\end{acknowledgments}

\section*{Data and Code Availability}
Python scripts and a Jupyter notebook that generate Figs.~\ref{fig:gain}--\ref{fig:topology} are publicly available at [https://github.com/solihinn17/symm-break-circ-phonon]. 

\appendix

\section{Circular bond modulation at the Dirac points}
\label{app:bonds}

With Eq.~\eqref{eq:bonds} the function $f$ of Eq.~\eqref{eq:H0} acquires the time-dependent part
\begin{align}
\delta f(\bm{k},\tau)=t\sum_{j}\mathrm{Re}\bigl[&\lambda_R e^{-i(\omega_0\tau-\theta_j)}\nonumber\\
&+\lambda_L e^{-i(\omega_0\tau+\theta_j)}\bigr]e^{i\bm{k}\cdot\bm{\delta}_j}.
\end{align}
The bond angles advance in steps of $2\pi/3$, $\theta_j=\theta_1+2\pi(j-1)/3$. At the Dirac point $K$ the Bloch phases advance by the same step in the opposite direction, $\bm{K}\cdot\bm{\delta}_j=\beta_1-2\pi(j-1)/3$. Writing $\mathrm{Re}[z]=(z+z^{*})/2$, the $R$ term proportional to $e^{-i\omega_0\tau}$ carries the phase $e^{i(\theta_j+\bm{K}\cdot\bm{\delta}_j)}$, which is the same for all three bonds, while the conjugate part proportional to $e^{i\omega_0\tau}$ carries $e^{-4\pi i(j-1)/3}$ and sums to zero. The $L$ term behaves in the opposite way, leaving the $\lambda_L^{*}e^{i\omega_0\tau}$ part. Up to constant phases that can be absorbed into the envelopes,
\begin{equation}
\delta f(\bm{K},\tau)=\tfrac32t\left(\lambda_Re^{-i\omega_0\tau}+\lambda_L^{*}e^{i\omega_0\tau}\right).
\end{equation}
Inserting $\delta f$ into Eq.~\eqref{eq:H0} gives Eq.~\eqref{eq:Hep} with the drive energies of Eq.~\eqref{eq:Adef}. At $K'$ the Bloch phases advance in the same direction as the bond angles, and the two components exchange their roles.

\section{Angular average of the saturation term}
\label{app:angular}

Let $D=A_R-A_Le^{2i\varphi}$. Then
\begin{equation}
|D|^2=|A_R|^2+|A_L|^2-A_R^{*}A_Le^{2i\varphi}-A_RA_L^{*}e^{-2i\varphi}.
\end{equation}
The product $D|D|^2$ contains terms proportional to $1$, $e^{\pm2i\varphi}$, and $e^{4i\varphi}$. Only the first kind survives the average over $\varphi$. Two products contribute to it. The product of $A_R$ with the first two terms of $|D|^2$ gives $A_R(|A_R|^2+|A_L|^2)$, and the product of $-A_Le^{2i\varphi}$ with $-A_RA_L^{*}e^{-2i\varphi}$ gives $A_R|A_L|^2$. Their sum is Eq.~\eqref{eq:angular}. The second contribution is an interference term between the two components, and it exists because both components couple to the same transition. It doubles the cross saturation.

\section{Steady states with a linear splitting}
\label{app:strain}

We use the Stokes parameters $S_0=|A_R|^2+|A_L|^2$, $S_z=|A_R|^2-|A_L|^2$, and $S_x+iS_y=2A_R^{*}A_L$, which satisfy $S_0^2=S_x^2+S_y^2+S_z^2$. Equations~\eqref{eq:lamb} with the added splitting terms give
\begin{align}
\hbar\dot S_z&=2(g-BS_0)S_z+\delta\,S_y,\\
\hbar\dot S_y&=(2g-3BS_0)S_y-\delta\,S_z,\\
\hbar\dot S_0&=2gS_0-B(3S_0^2-S_z^2),
\end{align}
and $S_x$ decays for $S_0>2g/3B$. In a steady state with $S_z\neq0$ the first two equations require $2(g-BS_0)(2g-3BS_0)=-\delta^2$. With $u=BS_0/g$ this condition is the second part of Eq.~\eqref{eq:strainbranch}. The third equation gives $S_z^2=(g/B)^2(3u^2-2u)$ and therefore $\chi=S_z/S_0=\pm(3-2/u)^{1/2}$. The function $2(3u-2)(1-u)$ has its maximum $1/6$ at $u=5/6$, which yields Eq.~\eqref{eq:deltac}.

For the full saturation model we follow the $R$ stationary branch continuously from $\delta=0$. Choose the common phase so that $A_R=a\cos\theta$ and $A_L=-ia\sin\theta$, with $0\leq\theta\leq\pi/4$. For the unsplit right-hand sides defined in Sec.~\ref{sec:handedness}, set $r=\mathrm{Re}\,f_R$ and $l=\mathrm{Im}\,f_L$. Adding the linear mixing terms gives $r=(\delta a/2)\sin\theta$ and $l=(\delta a/2)\cos\theta$. Resolving these equations along and perpendicular to the amplitude direction yields
\begin{align}
r\cos\theta-l\sin\theta &= 0,\nonumber\\
\delta &= \frac{2}{a}(r\sin\theta+l\cos\theta).
\label{eq:fullsplit}
\end{align}
We solve the first condition for $a>0$ at each angle and evaluate $\delta$ from the second. At the reference point, the maximum of $\delta(\theta)$ occurs at $\theta=0.4634$~rad. With 1200 energies, both 48 and 96 angles give the same fold at $0.04250\meV$. The opposite-handed branch follows by exchange symmetry.

\section{Some notes on numerical methods}
\label{app:numerics}

The energy integral in Eq.~\eqref{eq:avdef} uses a uniform midpoint grid up to $E_c$. The default quadrature uses 900 energies and 48 angles. The gain map in Fig.~\ref{fig:gain}(b) uses 500 energies. The circular-state curves in Fig.~\ref{fig:mass}(a,b) use 600 energies and bracketed root finding in Eq.~\eqref{eq:steady}. Independent adaptive energy integration changes the reference amplitude and local gap by less than $10^{-4}\meV$. The eight full-model trajectories in Fig.~\ref{fig:handedness}(a) use 500 energies, 32 angles, and Euler--Maruyama steps of $0.15\,\hbar/\mathrm{meV}$. The first plotted sample follows the first noise increment. In units of $\hbar/g$, the time step is 0.05 for the 400-run cubic ensemble and 0.02 for the bias and strain sweeps. The supplied code uses random seed 11.

We form the one-period propagator from the time-ordered product of $\exp[-iH(\bm{k},\tau_n)\Delta\tau/\hbar]$, with the Hamiltonian evaluated at the midpoint of each step. For $H=\bm b\cdot\bm\sigma$, each step has the closed form $\cos(b\Delta\tau/\hbar)-i\sin(b\Delta\tau/\hbar)\,\hat{\bm b}\cdot\bm\sigma$. The eigenphases and eigenvectors give the quasienergies and Floquet states. Figure~\ref{fig:mass}(c) uses 300 steps per period for $\hw/t=1,7$ and 900 for $0.07$. The maps in Fig.~\ref{fig:topology}(a,b) use a $60^2$ mesh and 160 steps. In panel~(c) we use 600 steps for $\hw/t\leq0.5$ and 200 at higher frequencies.

The bond vectors in Eq.~\eqref{eq:H0} fix the Bloch basis. For a reciprocal vector $\bm G$, each hopping phase acquires the same factor $e^{i\bm G\cdot\bm\delta_1}$. Consequently,
\begin{align}
H(\bm k+\bm G,\tau)&=D_{\bm G}H(\bm k,\tau)D_{\bm G}^\dagger,\nonumber\\
D_{\bm G}&=\mathrm{diag}\big(e^{i\bm G\cdot\bm\delta_1},1\big).
\end{align}
The one-period propagator obeys the same relation. For a forward link that crosses the boundary of the reciprocal cell, we multiply the wrapped neighbor eigenvector by $D_{\bm G}$ before forming the overlap. We compute the oriented plaquette phases of the lower band from these links \cite{Fukui2005}. Figure~\ref{fig:topology}(c) reports the smaller of the zero-quasienergy and zone-edge gaps over the sampled momenta. A frequency passes the resolution test if the Chern numbers on the $60^2$ and $90^2$ meshes agree, the minimum gap on the finer mesh exceeds $10^{-3}\,\hw$, and the two gaps differ by less than 25\% of the finer-mesh value.


\begin{thebibliography}{29}%
\makeatletter
\providecommand \@ifxundefined [1]{%
 \@ifx{#1\undefined}
}%
\providecommand \@ifnum [1]{%
 \ifnum #1\expandafter \@firstoftwo
 \else \expandafter \@secondoftwo
 \fi
}%
\providecommand \@ifx [1]{%
 \ifx #1\expandafter \@firstoftwo
 \else \expandafter \@secondoftwo
 \fi
}%
\providecommand \natexlab [1]{#1}%
\providecommand \enquote  [1]{``#1''}%
\providecommand \bibnamefont  [1]{#1}%
\providecommand \bibfnamefont [1]{#1}%
\providecommand \citenamefont [1]{#1}%
\providecommand \href@noop [0]{\@secondoftwo}%
\providecommand \href [0]{\begingroup \@sanitize@url \@href}%
\providecommand \@href[1]{\@@startlink{#1}\@@href}%
\providecommand \@@href[1]{\endgroup#1\@@endlink}%
\providecommand \@sanitize@url [0]{\catcode `\\12\catcode `\$12\catcode `\&12\catcode `\#12\catcode `\^12\catcode `\_12\catcode `\%12\relax}%
\providecommand \@@startlink[1]{}%
\providecommand \@@endlink[0]{}%
\providecommand \url  [0]{\begingroup\@sanitize@url \@url }%
\providecommand \@url [1]{\endgroup\@href {#1}{\urlprefix }}%
\providecommand \urlprefix  [0]{URL }%
\providecommand \Eprint [0]{\href }%
\providecommand \doibase [0]{https://doi.org/}%
\providecommand \selectlanguage [0]{\@gobble}%
\providecommand \bibinfo  [0]{\@secondoftwo}%
\providecommand \bibfield  [0]{\@secondoftwo}%
\providecommand \translation [1]{[#1]}%
\providecommand \BibitemOpen [0]{}%
\providecommand \bibitemStop [0]{}%
\providecommand \bibitemNoStop [0]{.\EOS\space}%
\providecommand \EOS [0]{\spacefactor3000\relax}%
\providecommand \BibitemShut  [1]{\csname bibitem#1\endcsname}%
\let\auto@bib@innerbib\@empty
\bibitem [{\citenamefont {Zhang}\ and\ \citenamefont {Niu}(2015)}]{ZhangNiu2015}%
  \BibitemOpen
  \bibfield  {author} {\bibinfo {author} {\bibfnamefont {L.}~\bibnamefont {Zhang}}\ and\ \bibinfo {author} {\bibfnamefont {Q.}~\bibnamefont {Niu}},\ }\bibfield  {title} {\bibinfo {title} {Chiral phonons at high-symmetry points in monolayer hexagonal lattices},\ }\href {https://doi.org/10.1103/PhysRevLett.115.115502} {\bibfield  {journal} {\bibinfo  {journal} {Phys. Rev. Lett.}\ }\textbf {\bibinfo {volume} {115}},\ \bibinfo {pages} {115502} (\bibinfo {year} {2015})}\BibitemShut {NoStop}%
\bibitem [{\citenamefont {Zhu}\ \emph {et~al.}(2018)\citenamefont {Zhu}, \citenamefont {Yi}, \citenamefont {Li}, \citenamefont {Xiao}, \citenamefont {Zhang}, \citenamefont {Yang}, \citenamefont {Kaindl}, \citenamefont {Li}, \citenamefont {Wang},\ and\ \citenamefont {Zhang}}]{Zhu2018}%
  \BibitemOpen
  \bibfield  {author} {\bibinfo {author} {\bibfnamefont {H.}~\bibnamefont {Zhu}}, \bibinfo {author} {\bibfnamefont {J.}~\bibnamefont {Yi}}, \bibinfo {author} {\bibfnamefont {M.-Y.}\ \bibnamefont {Li}}, \bibinfo {author} {\bibfnamefont {J.}~\bibnamefont {Xiao}}, \bibinfo {author} {\bibfnamefont {L.}~\bibnamefont {Zhang}}, \bibinfo {author} {\bibfnamefont {C.-W.}\ \bibnamefont {Yang}}, \bibinfo {author} {\bibfnamefont {R.~A.}\ \bibnamefont {Kaindl}}, \bibinfo {author} {\bibfnamefont {L.-J.}\ \bibnamefont {Li}}, \bibinfo {author} {\bibfnamefont {Y.}~\bibnamefont {Wang}},\ and\ \bibinfo {author} {\bibfnamefont {X.}~\bibnamefont {Zhang}},\ }\bibfield  {title} {\bibinfo {title} {Observation of chiral phonons},\ }\href {https://doi.org/10.1126/science.aar2711} {\bibfield  {journal} {\bibinfo  {journal} {Science}\ }\textbf {\bibinfo {volume} {359}},\ \bibinfo {pages} {579} (\bibinfo {year} {2018})}\BibitemShut {NoStop}%
\bibitem [{\citenamefont {H{\"u}bener}\ \emph {et~al.}(2018)\citenamefont {H{\"u}bener}, \citenamefont {De~Giovannini},\ and\ \citenamefont {Rubio}}]{Hubener2018}%
  \BibitemOpen
  \bibfield  {author} {\bibinfo {author} {\bibfnamefont {H.}~\bibnamefont {H{\"u}bener}}, \bibinfo {author} {\bibfnamefont {U.}~\bibnamefont {De~Giovannini}},\ and\ \bibinfo {author} {\bibfnamefont {A.}~\bibnamefont {Rubio}},\ }\bibfield  {title} {\bibinfo {title} {Phonon driven {F}loquet matter},\ }\href {https://doi.org/10.1021/acs.nanolett.7b05391} {\bibfield  {journal} {\bibinfo  {journal} {Nano Lett.}\ }\textbf {\bibinfo {volume} {18}},\ \bibinfo {pages} {1535} (\bibinfo {year} {2018})}\BibitemShut {NoStop}%
\bibitem [{\citenamefont {Oka}\ and\ \citenamefont {Aoki}(2009)}]{Oka2009}%
  \BibitemOpen
  \bibfield  {author} {\bibinfo {author} {\bibfnamefont {T.}~\bibnamefont {Oka}}\ and\ \bibinfo {author} {\bibfnamefont {H.}~\bibnamefont {Aoki}},\ }\bibfield  {title} {\bibinfo {title} {Photovoltaic {H}all effect in graphene},\ }\href {https://doi.org/10.1103/PhysRevB.79.081406} {\bibfield  {journal} {\bibinfo  {journal} {Phys. Rev. B}\ }\textbf {\bibinfo {volume} {79}},\ \bibinfo {pages} {081406(R)} (\bibinfo {year} {2009})}\BibitemShut {NoStop}%
\bibitem [{\citenamefont {Haldane}(1988)}]{Haldane1988}%
  \BibitemOpen
  \bibfield  {author} {\bibinfo {author} {\bibfnamefont {F.~D.~M.}\ \bibnamefont {Haldane}},\ }\bibfield  {title} {\bibinfo {title} {Model for a quantum {H}all effect without {L}andau levels: Condensed-matter realization of the parity anomaly},\ }\href {https://doi.org/10.1103/PhysRevLett.61.2015} {\bibfield  {journal} {\bibinfo  {journal} {Phys. Rev. Lett.}\ }\textbf {\bibinfo {volume} {61}},\ \bibinfo {pages} {2015} (\bibinfo {year} {1988})}\BibitemShut {NoStop}%
\bibitem [{\citenamefont {Yao}\ \emph {et~al.}(2026)\citenamefont {Yao}, \citenamefont {Zhang}, \citenamefont {Oka},\ and\ \citenamefont {Yokoyama}}]{Yao2026}%
  \BibitemOpen
  \bibfield  {author} {\bibinfo {author} {\bibfnamefont {D.}~\bibnamefont {Yao}}, \bibinfo {author} {\bibfnamefont {T.}~\bibnamefont {Zhang}}, \bibinfo {author} {\bibfnamefont {T.}~\bibnamefont {Oka}},\ and\ \bibinfo {author} {\bibfnamefont {T.}~\bibnamefont {Yokoyama}},\ }\bibfield  {title} {\bibinfo {title} {Magnetism and topology from circularly polarized phonon {F}loquet engineering},\ }\bibfield  {journal} {\bibinfo  {journal} {arXiv:2606.10854}\ }\href {https://doi.org/10.48550/arXiv.2606.10854} {10.48550/arXiv.2606.10854} (\bibinfo {year} {2026})\BibitemShut {NoStop}%
\bibitem [{\citenamefont {Lazzeri}\ \emph {et~al.}(2006)\citenamefont {Lazzeri}, \citenamefont {Piscanec}, \citenamefont {Mauri}, \citenamefont {Ferrari},\ and\ \citenamefont {Robertson}}]{Lazzeri2006}%
  \BibitemOpen
  \bibfield  {author} {\bibinfo {author} {\bibfnamefont {M.}~\bibnamefont {Lazzeri}}, \bibinfo {author} {\bibfnamefont {S.}~\bibnamefont {Piscanec}}, \bibinfo {author} {\bibfnamefont {F.}~\bibnamefont {Mauri}}, \bibinfo {author} {\bibfnamefont {A.~C.}\ \bibnamefont {Ferrari}},\ and\ \bibinfo {author} {\bibfnamefont {J.}~\bibnamefont {Robertson}},\ }\bibfield  {title} {\bibinfo {title} {Phonon linewidths and electron-phonon coupling in graphite and nanotubes},\ }\href {https://doi.org/10.1103/PhysRevB.73.155426} {\bibfield  {journal} {\bibinfo  {journal} {Phys. Rev. B}\ }\textbf {\bibinfo {volume} {73}},\ \bibinfo {pages} {155426} (\bibinfo {year} {2006})}\BibitemShut {NoStop}%
\bibitem [{\citenamefont {Lazzeri}\ and\ \citenamefont {Mauri}(2006)}]{LazzeriMauri2006}%
  \BibitemOpen
  \bibfield  {author} {\bibinfo {author} {\bibfnamefont {M.}~\bibnamefont {Lazzeri}}\ and\ \bibinfo {author} {\bibfnamefont {F.}~\bibnamefont {Mauri}},\ }\bibfield  {title} {\bibinfo {title} {Nonadiabatic {K}ohn anomaly in a doped graphene monolayer},\ }\href {https://doi.org/10.1103/PhysRevLett.97.266407} {\bibfield  {journal} {\bibinfo  {journal} {Phys. Rev. Lett.}\ }\textbf {\bibinfo {volume} {97}},\ \bibinfo {pages} {266407} (\bibinfo {year} {2006})}\BibitemShut {NoStop}%
\bibitem [{\citenamefont {Bonini}\ \emph {et~al.}(2007)\citenamefont {Bonini}, \citenamefont {Lazzeri}, \citenamefont {Marzari},\ and\ \citenamefont {Mauri}}]{Bonini2007}%
  \BibitemOpen
  \bibfield  {author} {\bibinfo {author} {\bibfnamefont {N.}~\bibnamefont {Bonini}}, \bibinfo {author} {\bibfnamefont {M.}~\bibnamefont {Lazzeri}}, \bibinfo {author} {\bibfnamefont {N.}~\bibnamefont {Marzari}},\ and\ \bibinfo {author} {\bibfnamefont {F.}~\bibnamefont {Mauri}},\ }\bibfield  {title} {\bibinfo {title} {Phonon anharmonicities in graphite and graphene},\ }\href {https://doi.org/10.1103/PhysRevLett.99.176802} {\bibfield  {journal} {\bibinfo  {journal} {Phys. Rev. Lett.}\ }\textbf {\bibinfo {volume} {99}},\ \bibinfo {pages} {176802} (\bibinfo {year} {2007})}\BibitemShut {NoStop}%
\bibitem [{\citenamefont {Li}\ \emph {et~al.}(2012)\citenamefont {Li}, \citenamefont {Luo}, \citenamefont {Hupalo}, \citenamefont {Zhang}, \citenamefont {Tringides}, \citenamefont {Schmalian},\ and\ \citenamefont {Wang}}]{Li2012}%
  \BibitemOpen
  \bibfield  {author} {\bibinfo {author} {\bibfnamefont {T.}~\bibnamefont {Li}}, \bibinfo {author} {\bibfnamefont {L.}~\bibnamefont {Luo}}, \bibinfo {author} {\bibfnamefont {M.}~\bibnamefont {Hupalo}}, \bibinfo {author} {\bibfnamefont {J.}~\bibnamefont {Zhang}}, \bibinfo {author} {\bibfnamefont {M.~C.}\ \bibnamefont {Tringides}}, \bibinfo {author} {\bibfnamefont {J.}~\bibnamefont {Schmalian}},\ and\ \bibinfo {author} {\bibfnamefont {J.}~\bibnamefont {Wang}},\ }\bibfield  {title} {\bibinfo {title} {Femtosecond population inversion and stimulated emission of dense {D}irac fermions in graphene},\ }\href {https://doi.org/10.1103/PhysRevLett.108.167401} {\bibfield  {journal} {\bibinfo  {journal} {Phys. Rev. Lett.}\ }\textbf {\bibinfo {volume} {108}},\ \bibinfo {pages} {167401} (\bibinfo {year} {2012})}\BibitemShut {NoStop}%
\bibitem [{\citenamefont {Gierz}\ \emph {et~al.}(2013)\citenamefont {Gierz}, \citenamefont {Petersen}, \citenamefont {Mitrano}, \citenamefont {Cacho}, \citenamefont {Turcu}, \citenamefont {Springate}, \citenamefont {St{\"o}hr}, \citenamefont {K{\"o}hler}, \citenamefont {Starke},\ and\ \citenamefont {Cavalleri}}]{Gierz2013}%
  \BibitemOpen
  \bibfield  {author} {\bibinfo {author} {\bibfnamefont {I.}~\bibnamefont {Gierz}}, \bibinfo {author} {\bibfnamefont {J.~C.}\ \bibnamefont {Petersen}}, \bibinfo {author} {\bibfnamefont {M.}~\bibnamefont {Mitrano}}, \bibinfo {author} {\bibfnamefont {C.}~\bibnamefont {Cacho}}, \bibinfo {author} {\bibfnamefont {I.~C.~E.}\ \bibnamefont {Turcu}}, \bibinfo {author} {\bibfnamefont {E.}~\bibnamefont {Springate}}, \bibinfo {author} {\bibfnamefont {A.}~\bibnamefont {St{\"o}hr}}, \bibinfo {author} {\bibfnamefont {A.}~\bibnamefont {K{\"o}hler}}, \bibinfo {author} {\bibfnamefont {U.}~\bibnamefont {Starke}},\ and\ \bibinfo {author} {\bibfnamefont {A.}~\bibnamefont {Cavalleri}},\ }\bibfield  {title} {\bibinfo {title} {Snapshots of non-equilibrium {D}irac carrier distributions in graphene},\ }\href {https://doi.org/10.1038/nmat3757} {\bibfield  {journal} {\bibinfo  {journal} {Nat. Mater.}\ }\textbf {\bibinfo {volume} {12}},\ \bibinfo {pages} {1119} (\bibinfo {year} {2013})}\BibitemShut {NoStop}%
\bibitem [{\citenamefont {Winzer}\ \emph {et~al.}(2013)\citenamefont {Winzer}, \citenamefont {Mali{\'c}},\ and\ \citenamefont {Knorr}}]{Winzer2013}%
  \BibitemOpen
  \bibfield  {author} {\bibinfo {author} {\bibfnamefont {T.}~\bibnamefont {Winzer}}, \bibinfo {author} {\bibfnamefont {E.}~\bibnamefont {Mali{\'c}}},\ and\ \bibinfo {author} {\bibfnamefont {A.}~\bibnamefont {Knorr}},\ }\bibfield  {title} {\bibinfo {title} {Microscopic mechanism for transient population inversion and optical gain in graphene},\ }\href {https://doi.org/10.1103/PhysRevB.87.165413} {\bibfield  {journal} {\bibinfo  {journal} {Phys. Rev. B}\ }\textbf {\bibinfo {volume} {87}},\ \bibinfo {pages} {165413} (\bibinfo {year} {2013})}\BibitemShut {NoStop}%
\bibitem [{\citenamefont {Girotto}\ and\ \citenamefont {Novko}(2023)}]{Girotto2023}%
  \BibitemOpen
  \bibfield  {author} {\bibinfo {author} {\bibfnamefont {N.}~\bibnamefont {Girotto}}\ and\ \bibinfo {author} {\bibfnamefont {D.}~\bibnamefont {Novko}},\ }\bibfield  {title} {\bibinfo {title} {Dynamical phonons following electron relaxation stages in photoexcited graphene},\ }\href {https://doi.org/10.1021/acs.jpclett.3c01905} {\bibfield  {journal} {\bibinfo  {journal} {J. Phys. Chem. Lett.}\ }\textbf {\bibinfo {volume} {14}},\ \bibinfo {pages} {8709} (\bibinfo {year} {2023})}\BibitemShut {NoStop}%
\bibitem [{\citenamefont {Ren}\ \emph {et~al.}(2024)\citenamefont {Ren}, \citenamefont {Rudner},\ and\ \citenamefont {Xiao}}]{Ren2024}%
  \BibitemOpen
  \bibfield  {author} {\bibinfo {author} {\bibfnamefont {Y.}~\bibnamefont {Ren}}, \bibinfo {author} {\bibfnamefont {M.}~\bibnamefont {Rudner}},\ and\ \bibinfo {author} {\bibfnamefont {D.}~\bibnamefont {Xiao}},\ }\bibfield  {title} {\bibinfo {title} {Light-driven spontaneous phonon chirality and magnetization in paramagnets},\ }\href {https://doi.org/10.1103/PhysRevLett.132.096702} {\bibfield  {journal} {\bibinfo  {journal} {Phys. Rev. Lett.}\ }\textbf {\bibinfo {volume} {132}},\ \bibinfo {pages} {096702} (\bibinfo {year} {2024})}\BibitemShut {NoStop}%
\bibitem [{\citenamefont {Brida}\ \emph {et~al.}(2013)\citenamefont {Brida}, \citenamefont {Tomadin}, \citenamefont {Manzoni}, \citenamefont {Kim}, \citenamefont {Lombardo}, \citenamefont {Milana}, \citenamefont {Nair}, \citenamefont {Novoselov}, \citenamefont {Ferrari}, \citenamefont {Cerullo},\ and\ \citenamefont {Polini}}]{Brida2013}%
  \BibitemOpen
  \bibfield  {author} {\bibinfo {author} {\bibfnamefont {D.}~\bibnamefont {Brida}}, \bibinfo {author} {\bibfnamefont {A.}~\bibnamefont {Tomadin}}, \bibinfo {author} {\bibfnamefont {C.}~\bibnamefont {Manzoni}}, \bibinfo {author} {\bibfnamefont {Y.~J.}\ \bibnamefont {Kim}}, \bibinfo {author} {\bibfnamefont {A.}~\bibnamefont {Lombardo}}, \bibinfo {author} {\bibfnamefont {S.}~\bibnamefont {Milana}}, \bibinfo {author} {\bibfnamefont {R.~R.}\ \bibnamefont {Nair}}, \bibinfo {author} {\bibfnamefont {K.~S.}\ \bibnamefont {Novoselov}}, \bibinfo {author} {\bibfnamefont {A.~C.}\ \bibnamefont {Ferrari}}, \bibinfo {author} {\bibfnamefont {G.}~\bibnamefont {Cerullo}},\ and\ \bibinfo {author} {\bibfnamefont {M.}~\bibnamefont {Polini}},\ }\bibfield  {title} {\bibinfo {title} {Ultrafast collinear scattering and carrier multiplication in graphene},\ }\href {https://doi.org/10.1038/ncomms2987} {\bibfield  {journal} {\bibinfo  {journal} {Nat. Commun.}\ }\textbf {\bibinfo {volume} {4}},\ \bibinfo {pages} {1987} (\bibinfo {year}
  {2013})}\BibitemShut {NoStop}%
\bibitem [{\citenamefont {Ryzhii}\ \emph {et~al.}(2007)\citenamefont {Ryzhii}, \citenamefont {Ryzhii},\ and\ \citenamefont {Otsuji}}]{Ryzhii2007}%
  \BibitemOpen
  \bibfield  {author} {\bibinfo {author} {\bibfnamefont {V.}~\bibnamefont {Ryzhii}}, \bibinfo {author} {\bibfnamefont {M.}~\bibnamefont {Ryzhii}},\ and\ \bibinfo {author} {\bibfnamefont {T.}~\bibnamefont {Otsuji}},\ }\bibfield  {title} {\bibinfo {title} {Negative dynamic conductivity of graphene with optical pumping},\ }\href {https://doi.org/10.1063/1.2717566} {\bibfield  {journal} {\bibinfo  {journal} {J. Appl. Phys.}\ }\textbf {\bibinfo {volume} {101}},\ \bibinfo {pages} {083114} (\bibinfo {year} {2007})}\BibitemShut {NoStop}%
\bibitem [{\citenamefont {Piscanec}\ \emph {et~al.}(2004)\citenamefont {Piscanec}, \citenamefont {Lazzeri}, \citenamefont {Mauri}, \citenamefont {Ferrari},\ and\ \citenamefont {Robertson}}]{Piscanec2004}%
  \BibitemOpen
  \bibfield  {author} {\bibinfo {author} {\bibfnamefont {S.}~\bibnamefont {Piscanec}}, \bibinfo {author} {\bibfnamefont {M.}~\bibnamefont {Lazzeri}}, \bibinfo {author} {\bibfnamefont {F.}~\bibnamefont {Mauri}}, \bibinfo {author} {\bibfnamefont {A.~C.}\ \bibnamefont {Ferrari}},\ and\ \bibinfo {author} {\bibfnamefont {J.}~\bibnamefont {Robertson}},\ }\bibfield  {title} {\bibinfo {title} {Kohn anomalies and electron-phonon interactions in graphite},\ }\href {https://doi.org/10.1103/PhysRevLett.93.185503} {\bibfield  {journal} {\bibinfo  {journal} {Phys. Rev. Lett.}\ }\textbf {\bibinfo {volume} {93}},\ \bibinfo {pages} {185503} (\bibinfo {year} {2004})}\BibitemShut {NoStop}%
\bibitem [{\citenamefont {Pisana}\ \emph {et~al.}(2007)\citenamefont {Pisana}, \citenamefont {Lazzeri}, \citenamefont {Casiraghi}, \citenamefont {Novoselov}, \citenamefont {Geim}, \citenamefont {Ferrari},\ and\ \citenamefont {Mauri}}]{Pisana2007}%
  \BibitemOpen
  \bibfield  {author} {\bibinfo {author} {\bibfnamefont {S.}~\bibnamefont {Pisana}}, \bibinfo {author} {\bibfnamefont {M.}~\bibnamefont {Lazzeri}}, \bibinfo {author} {\bibfnamefont {C.}~\bibnamefont {Casiraghi}}, \bibinfo {author} {\bibfnamefont {K.~S.}\ \bibnamefont {Novoselov}}, \bibinfo {author} {\bibfnamefont {A.~K.}\ \bibnamefont {Geim}}, \bibinfo {author} {\bibfnamefont {A.~C.}\ \bibnamefont {Ferrari}},\ and\ \bibinfo {author} {\bibfnamefont {F.}~\bibnamefont {Mauri}},\ }\bibfield  {title} {\bibinfo {title} {Breakdown of the adiabatic {B}orn-{O}ppenheimer approximation in graphene},\ }\href {https://doi.org/10.1038/nmat1846} {\bibfield  {journal} {\bibinfo  {journal} {Nat. Mater.}\ }\textbf {\bibinfo {volume} {6}},\ \bibinfo {pages} {198} (\bibinfo {year} {2007})}\BibitemShut {NoStop}%
\bibitem [{\citenamefont {Yan}\ \emph {et~al.}(2007)\citenamefont {Yan}, \citenamefont {Zhang}, \citenamefont {Kim},\ and\ \citenamefont {Pinczuk}}]{Yan2007}%
  \BibitemOpen
  \bibfield  {author} {\bibinfo {author} {\bibfnamefont {J.}~\bibnamefont {Yan}}, \bibinfo {author} {\bibfnamefont {Y.}~\bibnamefont {Zhang}}, \bibinfo {author} {\bibfnamefont {P.}~\bibnamefont {Kim}},\ and\ \bibinfo {author} {\bibfnamefont {A.}~\bibnamefont {Pinczuk}},\ }\bibfield  {title} {\bibinfo {title} {Electric field effect tuning of electron-phonon coupling in graphene},\ }\href {https://doi.org/10.1103/PhysRevLett.98.166802} {\bibfield  {journal} {\bibinfo  {journal} {Phys. Rev. Lett.}\ }\textbf {\bibinfo {volume} {98}},\ \bibinfo {pages} {166802} (\bibinfo {year} {2007})}\BibitemShut {NoStop}%
\bibitem [{\citenamefont {Lamb}(1964)}]{Lamb1964}%
  \BibitemOpen
  \bibfield  {author} {\bibinfo {author} {\bibfnamefont {W.~E.}\ \bibnamefont {Lamb}, \bibfnamefont {Jr.}},\ }\bibfield  {title} {\bibinfo {title} {Theory of an optical maser},\ }\href {https://doi.org/10.1103/PhysRev.134.A1429} {\bibfield  {journal} {\bibinfo  {journal} {Phys. Rev.}\ }\textbf {\bibinfo {volume} {134}},\ \bibinfo {pages} {A1429} (\bibinfo {year} {1964})}\BibitemShut {NoStop}%
\bibitem [{\citenamefont {Sargent}\ \emph {et~al.}(1974)\citenamefont {Sargent}, \citenamefont {Scully},\ and\ \citenamefont {Lamb}}]{Sargent1974}%
  \BibitemOpen
  \bibfield  {author} {\bibinfo {author} {\bibfnamefont {M.}~\bibnamefont {Sargent}, \bibfnamefont {III}}, \bibinfo {author} {\bibfnamefont {M.~O.}\ \bibnamefont {Scully}},\ and\ \bibinfo {author} {\bibfnamefont {W.~E.}\ \bibnamefont {Lamb}, \bibfnamefont {Jr.}},\ }\href {https://books.google.com/books?id=4S1HAQAAIAAJ} {\emph {\bibinfo {title} {Laser Physics}}}\ (\bibinfo  {publisher} {Addison-Wesley, Reading, MA},\ \bibinfo {year} {1974})\BibitemShut {NoStop}%
\bibitem [{\citenamefont {Ishioka}\ \emph {et~al.}(2008)\citenamefont {Ishioka}, \citenamefont {Hase}, \citenamefont {Kitajima}, \citenamefont {Wirtz}, \citenamefont {Rubio},\ and\ \citenamefont {Petek}}]{Ishioka2008}%
  \BibitemOpen
  \bibfield  {author} {\bibinfo {author} {\bibfnamefont {K.}~\bibnamefont {Ishioka}}, \bibinfo {author} {\bibfnamefont {M.}~\bibnamefont {Hase}}, \bibinfo {author} {\bibfnamefont {M.}~\bibnamefont {Kitajima}}, \bibinfo {author} {\bibfnamefont {L.}~\bibnamefont {Wirtz}}, \bibinfo {author} {\bibfnamefont {A.}~\bibnamefont {Rubio}},\ and\ \bibinfo {author} {\bibfnamefont {H.}~\bibnamefont {Petek}},\ }\bibfield  {title} {\bibinfo {title} {Ultrafast electron-phonon decoupling in graphite},\ }\href {https://doi.org/10.1103/PhysRevB.77.121402} {\bibfield  {journal} {\bibinfo  {journal} {Phys. Rev. B}\ }\textbf {\bibinfo {volume} {77}},\ \bibinfo {pages} {121402(R)} (\bibinfo {year} {2008})}\BibitemShut {NoStop}%
\bibitem [{\citenamefont {Xiao}\ \emph {et~al.}(2007)\citenamefont {Xiao}, \citenamefont {Yao},\ and\ \citenamefont {Niu}}]{Xiao2007}%
  \BibitemOpen
  \bibfield  {author} {\bibinfo {author} {\bibfnamefont {D.}~\bibnamefont {Xiao}}, \bibinfo {author} {\bibfnamefont {W.}~\bibnamefont {Yao}},\ and\ \bibinfo {author} {\bibfnamefont {Q.}~\bibnamefont {Niu}},\ }\bibfield  {title} {\bibinfo {title} {Valley-contrasting physics in graphene: Magnetic moment and topological transport},\ }\href {https://doi.org/10.1103/PhysRevLett.99.236809} {\bibfield  {journal} {\bibinfo  {journal} {Phys. Rev. Lett.}\ }\textbf {\bibinfo {volume} {99}},\ \bibinfo {pages} {236809} (\bibinfo {year} {2007})}\BibitemShut {NoStop}%
\bibitem [{\citenamefont {Mohiuddin}\ \emph {et~al.}(2009)\citenamefont {Mohiuddin}, \citenamefont {Lombardo}, \citenamefont {Nair}, \citenamefont {Bonetti}, \citenamefont {Savini}, \citenamefont {Jalil}, \citenamefont {Bonini}, \citenamefont {Basko}, \citenamefont {Galiotis}, \citenamefont {Marzari}, \citenamefont {Novoselov}, \citenamefont {Geim},\ and\ \citenamefont {Ferrari}}]{Mohiuddin2009}%
  \BibitemOpen
  \bibfield  {author} {\bibinfo {author} {\bibfnamefont {T.~M.~G.}\ \bibnamefont {Mohiuddin}}, \bibinfo {author} {\bibfnamefont {A.}~\bibnamefont {Lombardo}}, \bibinfo {author} {\bibfnamefont {R.~R.}\ \bibnamefont {Nair}}, \bibinfo {author} {\bibfnamefont {A.}~\bibnamefont {Bonetti}}, \bibinfo {author} {\bibfnamefont {G.}~\bibnamefont {Savini}}, \bibinfo {author} {\bibfnamefont {R.}~\bibnamefont {Jalil}}, \bibinfo {author} {\bibfnamefont {N.}~\bibnamefont {Bonini}}, \bibinfo {author} {\bibfnamefont {D.~M.}\ \bibnamefont {Basko}}, \bibinfo {author} {\bibfnamefont {C.}~\bibnamefont {Galiotis}}, \bibinfo {author} {\bibfnamefont {N.}~\bibnamefont {Marzari}}, \bibinfo {author} {\bibfnamefont {K.~S.}\ \bibnamefont {Novoselov}}, \bibinfo {author} {\bibfnamefont {A.~K.}\ \bibnamefont {Geim}},\ and\ \bibinfo {author} {\bibfnamefont {A.~C.}\ \bibnamefont {Ferrari}},\ }\bibfield  {title} {\bibinfo {title} {Uniaxial strain in graphene by {R}aman spectroscopy: {G} peak splitting, {G}r{\"u}neisen parameters, and sample
  orientation},\ }\href {https://doi.org/10.1103/PhysRevB.79.205433} {\bibfield  {journal} {\bibinfo  {journal} {Phys. Rev. B}\ }\textbf {\bibinfo {volume} {79}},\ \bibinfo {pages} {205433} (\bibinfo {year} {2009})}\BibitemShut {NoStop}%
\bibitem [{\citenamefont {Fukui}\ \emph {et~al.}(2005)\citenamefont {Fukui}, \citenamefont {Hatsugai},\ and\ \citenamefont {Suzuki}}]{Fukui2005}%
  \BibitemOpen
  \bibfield  {author} {\bibinfo {author} {\bibfnamefont {T.}~\bibnamefont {Fukui}}, \bibinfo {author} {\bibfnamefont {Y.}~\bibnamefont {Hatsugai}},\ and\ \bibinfo {author} {\bibfnamefont {H.}~\bibnamefont {Suzuki}},\ }\bibfield  {title} {\bibinfo {title} {Chern numbers in discretized {B}rillouin zone: Efficient method of computing spin {H}all conductances},\ }\href {https://doi.org/10.1143/JPSJ.74.1674} {\bibfield  {journal} {\bibinfo  {journal} {J. Phys. Soc. Jpn.}\ }\textbf {\bibinfo {volume} {74}},\ \bibinfo {pages} {1674} (\bibinfo {year} {2005})}\BibitemShut {NoStop}%
\bibitem [{\citenamefont {Nair}\ \emph {et~al.}(2008)\citenamefont {Nair}, \citenamefont {Blake}, \citenamefont {Grigorenko}, \citenamefont {Novoselov}, \citenamefont {Booth}, \citenamefont {Stauber}, \citenamefont {Peres},\ and\ \citenamefont {Geim}}]{Nair2008}%
  \BibitemOpen
  \bibfield  {author} {\bibinfo {author} {\bibfnamefont {R.~R.}\ \bibnamefont {Nair}}, \bibinfo {author} {\bibfnamefont {P.}~\bibnamefont {Blake}}, \bibinfo {author} {\bibfnamefont {A.~N.}\ \bibnamefont {Grigorenko}}, \bibinfo {author} {\bibfnamefont {K.~S.}\ \bibnamefont {Novoselov}}, \bibinfo {author} {\bibfnamefont {T.~J.}\ \bibnamefont {Booth}}, \bibinfo {author} {\bibfnamefont {T.}~\bibnamefont {Stauber}}, \bibinfo {author} {\bibfnamefont {N.~M.~R.}\ \bibnamefont {Peres}},\ and\ \bibinfo {author} {\bibfnamefont {A.~K.}\ \bibnamefont {Geim}},\ }\bibfield  {title} {\bibinfo {title} {Fine structure constant defines visual transparency of graphene},\ }\href {https://doi.org/10.1126/science.1156965} {\bibfield  {journal} {\bibinfo  {journal} {Science}\ }\textbf {\bibinfo {volume} {320}},\ \bibinfo {pages} {1308} (\bibinfo {year} {2008})}\BibitemShut {NoStop}%
\bibitem [{\citenamefont {Jago}\ \emph {et~al.}(2015)\citenamefont {Jago}, \citenamefont {Winzer}, \citenamefont {Knorr},\ and\ \citenamefont {Malic}}]{Jago2015}%
  \BibitemOpen
  \bibfield  {author} {\bibinfo {author} {\bibfnamefont {R.}~\bibnamefont {Jago}}, \bibinfo {author} {\bibfnamefont {T.}~\bibnamefont {Winzer}}, \bibinfo {author} {\bibfnamefont {A.}~\bibnamefont {Knorr}},\ and\ \bibinfo {author} {\bibfnamefont {E.}~\bibnamefont {Malic}},\ }\bibfield  {title} {\bibinfo {title} {Graphene as gain medium for broadband lasers},\ }\href {https://doi.org/10.1103/PhysRevB.92.085407} {\bibfield  {journal} {\bibinfo  {journal} {Phys. Rev. B}\ }\textbf {\bibinfo {volume} {92}},\ \bibinfo {pages} {085407} (\bibinfo {year} {2015})}\BibitemShut {NoStop}%
\bibitem [{\citenamefont {Rudner}\ and\ \citenamefont {Lindner}(2020)}]{Rudner2020}%
  \BibitemOpen
  \bibfield  {author} {\bibinfo {author} {\bibfnamefont {M.~S.}\ \bibnamefont {Rudner}}\ and\ \bibinfo {author} {\bibfnamefont {N.~H.}\ \bibnamefont {Lindner}},\ }\bibfield  {title} {\bibinfo {title} {Band structure engineering and non-equilibrium dynamics in {F}loquet topological insulators},\ }\href {https://doi.org/10.1038/s42254-020-0170-z} {\bibfield  {journal} {\bibinfo  {journal} {Nat. Rev. Phys.}\ }\textbf {\bibinfo {volume} {2}},\ \bibinfo {pages} {229} (\bibinfo {year} {2020})}\BibitemShut {NoStop}%
\bibitem [{\citenamefont {McIver}\ \emph {et~al.}(2020)\citenamefont {McIver}, \citenamefont {Schulte}, \citenamefont {Stein}, \citenamefont {Matsuyama}, \citenamefont {Jotzu}, \citenamefont {Meier},\ and\ \citenamefont {Cavalleri}}]{McIver2020}%
  \BibitemOpen
  \bibfield  {author} {\bibinfo {author} {\bibfnamefont {J.~W.}\ \bibnamefont {McIver}}, \bibinfo {author} {\bibfnamefont {B.}~\bibnamefont {Schulte}}, \bibinfo {author} {\bibfnamefont {F.-U.}\ \bibnamefont {Stein}}, \bibinfo {author} {\bibfnamefont {T.}~\bibnamefont {Matsuyama}}, \bibinfo {author} {\bibfnamefont {G.}~\bibnamefont {Jotzu}}, \bibinfo {author} {\bibfnamefont {G.}~\bibnamefont {Meier}},\ and\ \bibinfo {author} {\bibfnamefont {A.}~\bibnamefont {Cavalleri}},\ }\bibfield  {title} {\bibinfo {title} {Light-induced anomalous {H}all effect in graphene},\ }\href {https://doi.org/10.1038/s41567-019-0698-y} {\bibfield  {journal} {\bibinfo  {journal} {Nat. Phys.}\ }\textbf {\bibinfo {volume} {16}},\ \bibinfo {pages} {38} (\bibinfo {year} {2020})}\BibitemShut {NoStop}%
\end{thebibliography}
%

\end{document}